\documentclass[11pt]{article}
\usepackage{helvet}

\usepackage{fancyhdr}

\usepackage{amssymb,amsbsy,amsfonts,amsmath,amsthm,xspace}
\usepackage[top=1in, bottom=1in, left=1in, right=1in]{geometry}

\usepackage{amssymb,amsbsy,amsfonts,amsmath,amsthm,xspace}
\usepackage[utf8]{inputenc}
\usepackage{booktabs}
\usepackage{sectsty}
\sectionfont{\fontsize{11}{11}\selectfont}
\subsectionfont{\fontsize{11}{11}\selectfont}
\subsubsectionfont{\fontsize{11}{11}\selectfont}
\usepackage{graphicx}
\usepackage{caption}
\usepackage{subcaption}
\usepackage{setspace}
\usepackage{hyperref}
\usepackage{url}
\usepackage[toc,page]{appendix}
\usepackage{float}
\usepackage{natbib}
\usepackage{algorithm}
\usepackage{algorithmic}
\usepackage{titlesec}
\usepackage{cleveref}

\titlespacing*{\section}{0pt}{10pt}{5pt}
\titlespacing*{\subsection}{0pt}{6pt}{3pt}

\renewcommand{\mid}{\,\vert\,}

\hypersetup{
  colorlinks   = true,
  urlcolor     = blue,
  linkcolor    = blue,
  citecolor    = blue
}

\theoremstyle{definition}

\newtheorem{theorem}{Theorem}
\newtheorem{lemma}{Lemma}

\newtheorem{definition}{Definition}
\newtheorem{assumption}{Assumption}

\crefname{theorem}{Theorem}{Theorems}
\Crefname{theorem}{Theorem}{Theorems}
\crefname{lemma}{Lemma}{Lemmas}
\Crefname{lemma}{Lemma}{Lemmas}
\crefname{proposition}{Proposition}{Propositions}
\Crefname{proposition}{Proposition}{Propositions}
\crefname{corollary}{Corollary}{Corollaries}
\Crefname{corollary}{Corollary}{Corollaries}
\crefname{definition}{Definition}{Definitions}
\Crefname{definition}{Definition}{Definitions}
\crefname{assumption}{Assumption}{Assumptions}
\Crefname{assumption}{Assumption}{Assumptions}

\begin{document}

\begin{center}
\textbf{\large Structure-Preserving Network Anonymization Against Re-Identification Attacks}\\
\bigskip
Chenfeng Wu$^{1}$, Xuan Bi$^{2}$ and Tianxi Li$^{2}$\\
\medskip
$^{1}$City University of Hong Kong \qquad $^{2}$University of Minnesota
\end{center}

\begin{abstract}

Protecting released relational data, such as social networks, against re-identification attacks is an important challenge in data security research.
Existing methods predominantly modify the observed network structure directly before release.
These methods often defend against specific classes of re-identification attacks, but the protection either fails to extend to other attacks or over-perturbs the network and destroys the useful topological structure.
In this paper, we introduce REALM, Re-identification-resistant Entire-network Anonymization via the Latent-space Model, a new method that randomly perturbs a network in its latent space instead of editing the observed edges.
REALM fits a latent space model to the observed network and splits the nodes into two groups. For each group, it uses the other group as a reference to randomize the estimated latent positions on the probability scale. It then regenerates the released network from the perturbed positions.
The released network thus behaves like a fresh draw from the fitted model: global network structure is largely preserved, while the node-specific information that re-identification attacks exploit is randomized. We show that under a correctly specified model, the released network is guaranteed to have similar properties such as motif counts as the original one with high probability.
We also develop an evaluation protocol that enables a fair comparison of different defense methods.
Through extensive simulations and experiments on real networks, we compare REALM with several other defense methods under different re-identification attacks. We show that REALM reduces the accuracy of all the attacks we consider to nearly the chance level while largely preserving the network structure.

\end{abstract}


\section{Introduction}
\label{sec:intro}


Network data, in which nodes represent individuals and edges record their
relations and interactions, are increasingly collected and shared for research and commercial purposes~\citep{ji2017graph}.
Such networks may contain sensitive information about both the individuals and their relationships.
For example, in an organ donation network, the identities of donors and recipients (the nodes) are sensitive, since neither donors nor recipients want others to know who they are~\citep{roth2004kidney,marcus2023anonymity}.
In an HIV transmission survey network, both the identity of a node and its sexual relationships with others (the edges) are sensitive~\citep{helleringer2007sexual}.
Before such data are published or shared, node identifiers are routinely removed, a practice commonly referred to as naive anonymization~\citep{hay2008resisting}.
However, this practice may not prevent re-identification of the nodes.
Local structural features, such as the degree of a node and its connection pattern with the neighbors, can distinguish the node from the others in the network~\citep{backstrom2007wherefore}.
In their seminal work, Narayanan and Shmatikov~\citeyearpar{narayanan2009deanonymizing} showed that an adversary holding an auxiliary network over an overlapping population can re-identify a large fraction of the nodes in an anonymized social network from its topology alone.
This result has since motivated a variety of re-identification attacks~\citep{ji2017graph,saxena2024survey}.
From a data security perspective, these attacks are a serious risk, because a graph identification or matching algorithm can potentially reveal user identities in an anonymized network by reference to publicly available data.
The threat is even more serious given the abundance of auxiliary information. Many users maintain accounts on multiple platforms, so an attacker can obtain an auxiliary network from one platform (e.g., Twitter) to de-anonymize another (e.g., Foursquare)~\citep{shu2017user,kong2013inferring}.
Therefore, how to release network data with \emph{resistance to re-identification attacks}, while \emph{preserving the network structure} for proper downstream analysis, has become a pressing problem. A safe network release mechanism has to modify the network in a nontrivial way to protect the identities. We call such a protective processing of the network data a \emph{network defense method}. Notice that there is a trade-off between re-identification resistance and structural distortion.
 Aggressive modification can reduce the re-identification risk considerably, but it may also destroy topological or structural characteristics that are important for the utility of the network. In contrast, a weaker perturbation preserves these characteristics better, but leaves enough information for re-identification attacks to succeed.

Most existing defense methods are based on graph modifications that edit the observed edges directly, either at random or under a structural constraint~\citep{casasroma2017survey,ying2008randomizing,liu2008towards,mittal2013preserving}.
These methods are simple and widely used, but they do not model the process that generated the network. In the modification procedure, only a few topological metrics, such as the network density or the node degrees, are preserved, so structural properties that are not explicitly constrained can drift in an uncontrolled way. This is a serious limitation in practice, since in most applications the structures needed for downstream analysis go far beyond the few metrics considered in the modification. As we will show empirically, such restrictions lead to an inferior protection-utility trade-off. Either the protection fails to hold against a broad range of recent attacks, or the perturbation needed to suppress the re-identification performance seriously degrades the network structure.

Our idea to resolve this problem is to approximate the overall network structure by a data-generating model and then preserve the corresponding statistical properties, instead of focusing on a few pre-specified topological metrics. We propose REALM, Re-identification-resistant Entire-network Anonymization via the Latent-space Model, a model-based defense framework that perturbs the network in its latent space.
REALM embeds each node in a low-dimensional latent space using a model-based approach~\citep{hoff2002latent,ma2020universal}.
Following the idea of~\citet{liu2025grand}, REALM then randomizes the estimated latent positions of all nodes on the probability scale. We split the nodes into two groups and perturb each group using the latent distribution estimated from the other group.
The released network is then regenerated from the perturbed positions. The model gives us a statistical basis for perturbing the latent positions instead of editing the edges directly under a few constraints. The advantage is that we can account for all aspects of the network structure at the same time, up to the approximation error of the model.

Our paper makes the following contributions.
Methodologically, we propose REALM, a defense framework that perturbs a network in its latent space. The latent space model used in the procedure is modular and can be replaced according to practical needs.
Theoretically, we show that, under a correctly specified latent space model, the distributional properties of the latent vectors of the original network are asymptotically preserved. In particular, the motif densities of the released network, such as the edge and triangle densities, asymptotically match those of the original network. 
Empirically, in simulation studies and real data examples, we show that REALM is resistant to re-identification attacks and compares favorably with several benchmark network defense methods.

The rest of the paper is organized as follows.
Section~\ref{sec:related} reviews node re-identification attacks and defense methods and discusses their relation to REALM.
Section~\ref{sec:setup} formalizes the defense problem and introduces the latent space model that motivates the design of REALM.
Section~\ref{sec:method} presents the REALM framework.
Section~\ref{sec:consistency} establishes the asymptotic properties of REALM.
Section~\ref{sec:experiments} develops the evaluation protocol and reports experiments on simulated networks.
Section~\ref{subsec:res-real} illustrates REALM on real-world data. Section~\ref{sec:conclusion} concludes the paper.

\section{Related Work}
\label{sec:related}
We will start with a review of re-identification attacks on anonymized networks, as well as the defense methods against these re-identification attacks. 

\subsection{Re-identification Attacks}
\label{subsec:attacks}

A re-identification attack typically involves two networks, an anonymized network released by the data owner and an auxiliary network with known node identities. The node sets of the two networks do not have to be identical.
The attack seeks the (potentially partial) node correspondence between the two networks, so that the identities in the auxiliary network can be transferred to the released network.
To find this correspondence, re-identification attacks build on network alignment methods, also known as graph matching~\citep{saxena2024survey,park2023gradalign}, which have been widely used in pattern recognition and computer vision~\citep{zhou2016factorized,lyzinski2016relax,wang2022neural,saadeldin2021goat,yu2023seedgnn}.
Existing re-identification attacks differ in two independent aspects, the network representation they operate on and the matching strategy they use to produce the node correspondence.
The representations include node embeddings learned from the network, topological signatures derived from its structure, and the raw graph.
The matching strategy falls into one of three categories: permutation matching, similarity-based matching, and alignment learning.
Systematic evaluations of structure-based attacks~\citep{ji2015secgraph} and of graph alignment algorithms~\citep{skitsas2023comprehensive} found that no single method was the most effective in all settings.

Permutation matching attacks formulate re-identification as an explicit assignment optimization problem over node permutations.
Though the original problem is NP-hard, practical attacks rely on its tractable relaxations or approximations~\citep{lyzinski2016relax,fishkind2019seeded}. For example, \citet{saadeldin2021goat} works directly on the raw adjacency matrices and solves a relaxed problem with an optimal-transport solver. OmniMatch \citep{qi2025omnimatch} instead compares the estimated latent positions of the nodes, and it can align the networks asymptotically even when their edges are independent~\citep{qi2025omnimatch}.

Similarity-based attacks instead assign a similarity score to each node pair and then find the matching from the scores.
The seed-and-expand attack~\citep{narayanan2009deanonymizing}, referred to as the N\&S attack, uses topological signatures and expands from the seeds by repeatedly matching the unmatched node pair whose neighborhoods are most consistent.
RoleSim++~\citep{shao2019fast} removes the need for seeds altogether. It scores node pairs by a recursively defined role similarity~\citep{jin2011rolesim} that depends only on the surrounding topology.
The distance-vector attack~\citep{srivatsa2012deanonymizing} pairs the top-ranked nodes in the two networks according to their betweenness centrality, and then matches the remaining nodes by the similarity of their geodesic distance vectors to the top-ranked nodes.

Alignment-learning attacks replace hand-designed objectives and similarity scores with a matcher trained end to end.
SeedGNN~\citep{yu2023seedgnn} is a graph neural network trained for seeded graph matching. It propagates the seed correspondences through learned layers to predict the full correspondence.

As can be seen, different attacks focus on different aspects of the network. A defense method that edits edges to protect one aspect may not remain effective against all categories of attacks. However, since REALM introduces the perturbation at the embedding level instead of the edge level, it can be effective against a much wider range of attacks. We will evaluate REALM against representative re-identification attacks from every category above. Section~\ref{sec:experiments} shows that REALM reduces the accuracy of each of these attacks to the chance level.

\subsection{Defense Methods against Re-identification}
\label{subsec:defenses}
The simplest defense, and still the default practice for releasing a network, is anonymization, which removes the identifiers and publishes the topology unchanged~\citep{hay2007anonymizing,ji2015secgraph,ji2017graph}.
However, most re-identification attacks can easily get around this defense and re-identify individual nodes~\citep{narayanan2009deanonymizing,ji2015secgraph,saadeldin2021goat,qi2025omnimatch,shao2019fast,srivatsa2012deanonymizing,yu2023seedgnn}.
Early graph modification methods strengthened this practice with $k$-anonymity, borrowed from the anonymization of tabular microdata~\citep{samarati2001protecting,sweeney2002kanonymity}. For example, $k$-degree anonymity edits the graph until every degree value is shared by at least $k$ nodes, so that the degree alone can no longer single out an individual~\citep{liu2008towards}.
However, this guarantee is tied to the node degree and does not hold against attacks that use richer neighborhood structure~\citep{ji2015secgraph,ji2017graph}.
Other graph modification methods perturb the observed edges at random or under a global structural constraint~\citep{casasroma2017survey}.
Random addition and deletion inserts and removes a prescribed number of edges, and spectrum-preserving randomization selects these edits so that a few selected eigenvalues of the graph are approximately maintained~\citep{ying2008randomizing}.
Random-walk rewiring instead replaces each edge with one connecting to the endpoint of a short random walk, which preserves the coarse-scale connectivity while mixing the local neighborhoods~\citep{mittal2013preserving}.
Whether random edge perturbation can reach a meaningful level of anonymity without degrading the network structure is still an open question~\citep{hay2007anonymizing,ying2009comparisons,bonchi2011identity}.
A later systematic evaluation, SecGraph~\citep{ji2015secgraph}, concluded that all the defenses it examined, including random edge perturbation, $k$-degree anonymity and random-walk rewiring, were vulnerable to several or all of the attacks it evaluated.

The methods above share a common limitation: the edits are made without a reference model of the network, so every global property that is not explicitly protected drifts in an uncontrolled way.

\section{Problem Setup and Preliminaries}
\label{sec:setup}
\subsection{Threat Model and Defense Goal}
\label{subsec:setup}

We consider an undirected network on $n$ nodes with adjacency matrix $A \in \{0,1\}^{n \times n}$ and node set $V := [n]$. The data owner applies a defense mechanism $\mathcal{M}$ to $A$ and releases the protected network $\tilde{A} := \mathcal{M}(A)$.

\textit{Threat model.}
The adversary observes the released network $\tilde{A}$ but not the original network $A$. The adversary also has access to an auxiliary network with adjacency matrix $A' \in \{0,1\}^{n' \times n'}$ on a node set $V'$ with $n' := |V'|$, which partially overlaps with $V$ (for example, an earlier crawl of the same platform or a network from a separate platform).
We write $S \subseteq V$ for the set of nodes of $A$ that also appear in $A'$, and $\pi^{\ast}: S \to V'$ for the true correspondence, with $\pi^{\ast}(i)$ the node of $A'$ representing the same entity as node $i$ of $A$. A seeded attack additionally receives a subset of the correct node pairs $(i, \pi^{\ast}(i))$ as seeds, while a seedless attack receives none~\citep{shao2019fast}.
The mechanism $\mathcal{M}$ may be public, but its realized randomness, such as the added noise, is hidden from the adversary.
The adversary aims to produce a matching $\hat{\pi}$ between the nodes of $A'$ and those of $\tilde{A}$ that agrees with $\pi^{\ast}$ on as many shared nodes as possible. 

\textit{Defense goals.}
The defender (the data owner) aims to design $\mathcal{M}$ to keep the re-identification accuracy of any attack on $(A', \tilde{A})$ low while keeping $\tilde{A}$ structurally close to $A$. Since the two goals compete, the evaluation of a defense has to cover the trade-off between them.

\subsection{Latent Space Model and Correlated Networks}
\label{subsec:lsm}

We regard $A$ and $A'$ as two noisy observations of a common latent structure~\citep{pedarsani2011privacy} and formalize this view with a latent space model (Definition~\ref{def:lsm}).
The idea of a latent space \citep{hoff2002latent} has been widely used in modeling real-world networks \citep{marenco2022online,navarro2022joint,fiori2023gradient}.

\begin{definition}[Latent space model]\label{def:lsm}
A network $A$ is generated from the latent space model if there exists a distribution $F$ (unknown) on $\mathbb{R}^{p}$ and a known symmetric generative function $W : \mathbb{R}^{p} \times \mathbb{R}^{p} \to [0,1]$ such that $A$ can be generated through the procedure below:
\begin{equation}\label{eq:lsm}
x_1, \dots, x_n \overset{\mathrm{iid}}{\sim} F,
\quad
A_{ij} \overset{\mathrm{ind.}}{\sim} \mathrm{Bernoulli}\bigl(W(x_i, x_j)\bigr),
\quad i < j .
\end{equation}
\end{definition}

Here $x_i$ is the latent vector of node $i$ and $p$ is the latent dimension.
Definition~\ref{def:lsm} covers many familiar network models as special cases~\citep{mclevey2023sage}, and our method applies to any of them. As a concrete example, we use the \emph{sigmoid inner-product model} throughout the paper, in which $x_i = (\alpha_i, z_i) \in \mathbb{R}^{d+1}$ consists of a degree-heterogeneity parameter $\alpha_i$ and a latent position $z_i \in \mathbb{R}^{d}$, and
\begin{equation}\label{eq:w}
W(x_i, x_j) = \sigma(\theta_{ij}), \qquad \theta_{ij} = \alpha_i + \alpha_j + z_i^{\top} z_j ,
\end{equation}
where $\sigma(t) = 1/(1 + e^{-t})$, so that $\operatorname{logit} \Pr(A_{ij} = 1 \mid x_i, x_j) = \theta_{ij}$.
This subclass is flexible and provides a good approximation even when $W$ is misspecified \citep{ma2020universal,davison2023asymptotics}. Note that here $p = d + 1$.

We assume that both $A$ and $A'$ follow the latent space model, with each shared node carrying the same latent vector in both networks. Conditional on the latent vectors, however, the two networks need not be independent, since for shared nodes $i$ and $j$ the entries $A_{ij}$ and $A'_{ij}$ record the same pair of entities. Their correlation measures how closely the two networks replicate each other at the dyad level, and therefore how difficult the attack is. Following~\citet{pedarsani2011privacy,lyzinski2014seeded}, we use the following form of dependence.

We label the nodes of $A'$ so that $\pi^{\ast}(i) = i$ for $i \in S$, which makes $S = V \cap V'$ and lets $A_{ij}$ and $A'_{ij}$ refer to the same dyad exactly when $\{i,j\} \subseteq S$. This labeling is only a notational convenience (the adversary does not observe it, and recovering it is the attack task).

\begin{definition}[$\rho$-correlated pair from the latent space model]\label{def:corr}
Let $F$ and $W$ be as in Definition~\ref{def:lsm} and let $\rho \in [0,1]$. We say that $(A, A')$ is a \emph{$\rho$-correlated pair} if it is generated as follows.
\begin{enumerate}
\item[(i)] \emph{Latent vectors.}
Draw $x_v \overset{\mathrm{iid}}{\sim} F$ for $v \in V \cup V'$, and set $P_{uv} := W(x_u, x_v)$ for all $u \neq v$.
\item[(ii)] \emph{Released network.}
Conditional on $\{x_v\}$, draw
\begin{equation}\label{eq:rho}
A_{ij} \overset{\mathrm{ind.}}{\sim} \mathrm{Bernoulli}(P_{ij}), \qquad i < j,\ i, j \in V .
\end{equation}
\item[(iii)] \emph{Auxiliary network.}
Conditional on $\{x_v\}$ and $A$, and independently across pairs $i < j$ in $V'$, draw
\begin{equation}\label{eq:cond}
A'_{ij} =
\begin{cases}
A_{ij} & \text{with probability } \rho, \\
\mathrm{Bernoulli}(P_{ij}) & \text{with probability } 1 - \rho,
\end{cases}
\end{equation}
if $\{i,j\} \subseteq S$, and $A'_{ij} \sim \mathrm{Bernoulli}(P_{ij})$ if $\{i,j\} \not\subseteq S$. Conditional on the latent vectors, all fresh random draws in this step are independent of $A$.
\end{enumerate}
\end{definition}

Definition~\ref{def:corr} indicates the following. First, $A$ and $A'$ each follow the latent space model with the same $F$ and $W$.
Second, conditional on the latent vectors, the elements of the three collections
\begin{equation}\label{eq:dyad-indep}
\begin{aligned}
&\bigl\{(A_{ij}, A'_{ij}) : i<j,\ \{i,j\} \subseteq S\bigr\}, \\
&\bigl\{A_{ij} : i<j,\ \{i,j\} \subseteq V,\ \{i,j\} \not\subseteq S\bigr\}, \\
&\bigl\{A'_{ij} : i<j,\ \{i,j\} \subseteq V',\ \{i,j\} \not\subseteq S\bigr\}
\end{aligned}
\end{equation}
are mutually independent, so the two networks are coupled only within shared dyads.

Third, for every shared dyad with $P_{ij} \in (0,1)$, a direct calculation gives
\begin{equation}\label{eq:corr}
\mathrm{Corr}\bigl(A_{ij}, A'_{ij} \mid \{x_v\}\bigr)
= \frac{\mathbb{E}\bigl(A_{ij} A'_{ij} \mid \{x_v\}\bigr) - P_{ij}^{2}}{P_{ij}\,(1 - P_{ij})}
= \rho .
\end{equation}
We use the constructive form \eqref{eq:cond} following \citet{lyzinski2016relax,pantazis2022importance}, since it also covers $P_{ij} \in \{0,1\}$ and makes the independence structure explicit.
When $\rho = 0$, $A'$ is an independent draw from the same latent space model, and when $\rho = 1$, $A'_{ij} = A_{ij}$ on every shared dyad.

\section{The Proposed REALM Framework}
\label{sec:method}
This section presents REALM, a model-based defense framework that perturbs the latent representations of the nodes and releases a protected network containing all of the nodes.

\subsection{Latent Space Cross-Randomization}
\label{subsec:psr}
REALM starts by estimating the node embeddings from the adjacency matrix $A$ under the latent space model. The embedding of a node summarizes its connection pattern, and we call it the latent record of the node, written as $\hat{x}_i = (\hat{\alpha}_i, \hat{z}_i)$, in which $\hat{\alpha}_i$ is the estimated degree parameter and $\hat{z}_i$ is the estimated latent position of node $i$. The record has dimension $p = d+1$, where $d$ is the dimension of the latent space.
The records can be estimated by maximizing the log-likelihood of $A$ with the projected gradient descent algorithm of \citet{ma2020universal}, denoted by \textsc{LSM-PGD} in Algorithm~\ref{alg:dpmlsm}. Convergence guarantees and statistical error rates of these estimators are established in \citet{ma2020universal}.

Next, we introduce the randomization step of REALM. The idea is to perturb the latent record of each node to obscure node-specific information while keeping the distribution of the records approximately the same as in the original data. Motivated by the distribution-invariant privatization (DIP) mechanism of \citet{bi2023distribution}, we split the nodes as in \citet{chen2018network,qi2026multivariate} to obtain an internal reference distribution.

Specifically, the $n$ nodes are randomly partitioned into two groups $S$ and $S'$ of sizes $n_1 = \lfloor n/2 \rfloor$ and $n-n_1$. We describe the perturbation of the nodes in $S$, which uses the records of $S'$ as the reference. For simplicity of presentation, we first describe the univariate mechanism for $p=1$ and then extend it to a general dimension $p$.

Suppose for the moment that a univariate random variable $X$ has a known continuous CDF $F$ with inverse $F^{-1}$. REALM perturbs $X$ in three steps.
First, the probability integral transform maps $X$ to $F(X)$, which is uniformly distributed on $[0,1]$.
Second, an independent Laplace noise $e \sim \mathrm{Laplace}(0, \tau)$ is added to $F(X)$.
Finally, a nonlinear transformation $H$ maps $F(X)+e$ back to the scale of $X$. Let $G_{\tau}$ denote the distribution function of $U+e$, where $U\sim\mathrm{Uniform}[0,1]$ is independent of $e$.
In summary, the univariate mechanism releases
\begin{equation}\label{eq:psr1}
\tilde{X} \;=\; H\bigl( F(X) + e \bigr),
\qquad H(\cdot) \;=\; F^{-1} \!\circ G_{\tau}(\cdot),
\end{equation}
where $\circ$ denotes function composition. Since $F(X)+e$ has distribution function $G_{\tau}$, it is easy to see that $\tilde{X}$ in \eqref{eq:psr1} follows exactly the distribution $F$, even though the random noise $e$ has been introduced. Therefore, the mechanism perturbs each individual value, which protects it from re-identification, while preserving the distribution.

In the multivariate case ($p>1$), REALM applies the univariate mechanism \eqref{eq:psr1} to one coordinate at a time.
Suppose the random vector $X = (X_1, \dots, X_p)$ has known continuous conditional CDFs $F_j(\,\cdot \mid x_{1:j-1})$, $j = 1, \dots, p$, where $F_1$ denotes the marginal distribution function of $X_1$, and let the record $x = (x_1, \dots, x_p)$ be a realization of $X$.
The multivariate mechanism perturbs the whole record coordinate by coordinate, conditioning each coordinate on the ones before it, by the conditional analogue of \eqref{eq:psr1}:
\begin{equation}\label{eq:psr}
\begin{aligned}
\tilde{x}_j &= H_j\bigl( F_j(x_j \mid x_{1:j-1}) + e_j \bigr), \\
H_j(\cdot) &= F_j^{-1}\bigl( G_{\tau}(\cdot) \bigm| \tilde{x}_{1:j-1} \bigr),
\end{aligned}
\end{equation}
where $e_1, \dots, e_p$ are independent $\mathrm{Laplace}(0, \tau)$ noises. Notice that the forward transform conditions on the original coordinates $x_{1:j-1}$, while the inverse transform conditions on the already perturbed coordinates $\tilde{x}_{1:j-1}$. By the same argument as in the univariate case, the perturbed record $\tilde{x}$ follows exactly the joint distribution of $X$.

The noise scale $\tau > 0$ is the protection strength parameter of REALM.
A larger $\tau$ gives a larger perturbation of the records, and therefore stronger resistance to re-identification.
We set $\tau = p$ as the default, where $p = d+1$ is the dimension of the latent record. In practice, the data owner can adjust $\tau$ to the requirements of a specific release by trial and error.

In practice, the true (conditional) CDFs are unknown, so we replace them by the empirical CDFs estimated from the node records in $S'$. Since all nodes are assumed to follow the same latent distribution and the partition into $S$ and $S'$ is completely random, we expect the empirical CDFs estimated from $S'$ to approximate the true CDFs very well. Notice that the perturbation of the nodes in $S$ is introduced on the probability scale, that is, on $F(X)$, with the estimated distribution from $S'$ as the cross reference. We therefore call the algorithm Probability-Scale Cross-Randomization (PCR), summarized in Algorithm~\ref{alg:psr}. As in cross-validation, we use the records in $S'$ as the reference to perturb the nodes in $S$ and vice versa. Thus each node receives a new latent record $\tilde{x}_i$.

\begin{algorithm}[!t]
\caption{Probability-Scale Cross-Randomization (PCR)}
\label{alg:psr}
  \begin{algorithmic}[1]
  \REQUIRE records $\hat{x}_i$, $i \in S$; reference records $\hat{x}_h$, $h \in S'$; dimension $p$; strength parameter
  $\tau$
  \ENSURE perturbed records $\tilde{x}_i$, $i \in S$
  \STATE Estimate the empirical conditional CDFs $\hat{F}_j(\cdot|\cdot)$ and their inverses, $j= 1,\ldots, p$, from the reference records $\hat{x}_h$, $h \in S'$.
  \FORALL{$i \in S$}
    \FOR{$j = 1$ \TO $p$}
      \STATE perturb $\hat{x}_{ij}$ into $\tilde{x}_{ij}$ following \eqref{eq:psr} with noise scale $\tau$,
  with $\hat{F}_j(\,\cdot \mid \hat{x}_{i,1:j-1})$ and $\hat{F}_j^{-1}(\,\cdot \mid \tilde{x}_{i,1:j-1})$ estimated
  from the reference records
    \ENDFOR
  \ENDFOR
  \RETURN $\tilde{x}_i$, $i \in S$
  \end{algorithmic}
\end{algorithm}

\subsection{Density Correction and Edge Generation}

From the perturbed records, the latent space model gives the connection probabilities of the perturbed network, $\tilde{P}_{ij} = W(\tilde{x}_i, \tilde{x}_j) = \sigma(\tilde{\theta}_{ij})$ with $\tilde{\theta}_{ij} = \tilde{\alpha}_i + \tilde{\alpha}_j + \tilde{z}_i^{\top} \tilde{z}_j$.

However, one more step is needed in practice to preserve the network structure well. The estimation procedure of \citet{ma2020universal} may introduce a bias in the edge density implied by $\tilde{P}$. Therefore, we add a density correction, so that the expected edge density of the released network matches that of the original network. In particular, the correction iterates the following update until convergence:
\begin{equation}
\label{eq:calib}
\tilde{\alpha}_i \;\leftarrow\; \tilde{\alpha}_i \;+\; \tfrac{1}{2}\,\log\frac{\bar{d}(A)}{\bar{d}(\tilde{P})},
\qquad i = 1, \dots, n,
\end{equation}
where $\bar{d}(A)$ is the edge density of $A$ and $\bar{d}(\tilde{P})$ is the expected edge density under the current $\tilde{P}$. Notice that the correction uses only the aggregate statistic $\bar{d}(A)$ of the original network, so it does not bring node-specific information of the original network back into the release.

After the density correction, the edges are drawn independently under the latent space model, $\tilde{A}_{ij} \sim \mathrm{Bernoulli}(\tilde{P}_{ij})$ for $i < j$, and the resulting network $\tilde{A}$ is released. The complete REALM procedure is given in Algorithm~\ref{alg:dpmlsm}.

\begin{algorithm}[t]
\caption{REALM: protected network release}
\label{alg:dpmlsm}
\begin{algorithmic}[1]
\REQUIRE adjacency matrix $A$, latent dimension $d$, split size $n_1$, strength parameter $\tau$, tolerance $\mathrm{tol}$
\ENSURE released protected network $\tilde{A}$
\STATE $(\hat{\alpha}, \hat{Z}) \leftarrow \textsc{LSM-PGD}(A, d)$; \quad $\hat{x}_i \leftarrow (\hat{\alpha}_i, \hat{z}_i)$, $i \in [n]$
\STATE partition $[n]$ at random into $S$ and $S'$ with $|S| = n_1$
\STATE $\{\tilde{x}_i\}_{i \in S} \leftarrow \mathrm{PCR}\bigl(\{\hat{x}_i\}_{i \in S};\, \tau,\, \{\hat{x}_i\}_{i \in S'}\bigr)$ by Algorithm~\ref{alg:psr}
\STATE $\{\tilde{x}_i\}_{i \in S'} \leftarrow \mathrm{PCR}\bigl(\{\hat{x}_i\}_{i \in S'};\, \tau,\, \{\hat{x}_i\}_{i \in S}\bigr)$ by Algorithm~\ref{alg:psr}
\STATE $\tilde{\theta}_{ij} \leftarrow \tilde{\alpha}_i + \tilde{\alpha}_j + \tilde{z}_i^{\top}\tilde{z}_j$; \quad $\tilde{P}_{ij} \leftarrow \sigma(\tilde{\theta}_{ij})$
\WHILE{$\bigl|\bar{d}(\tilde{P}) - \bar{d}(A)\bigr| > \mathrm{tol}$}
\STATE update $\tilde{\alpha}_1, \dots, \tilde{\alpha}_n$ by \eqref{eq:calib}; recompute $\tilde{P}$
\ENDWHILE
\STATE draw $\tilde{A}_{ij} \sim \mathrm{Bernoulli}(\tilde{P}_{ij})$ independently for $i < j$, and set $\tilde{A}_{ji} = \tilde{A}_{ij}$
\end{algorithmic}
\end{algorithm}

REALM is motivated by the GRAND algorithm of \citet{liu2025grand}. GRAND is designed for network privatization under differential privacy \citep{dwork2006calibrating}, a goal related to but different from re-identification resistance. The methods therefore differ in two main respects. First, GRAND requires an external hold-out network as the reference for privatization, while REALM takes $A$ alone and releases $\tilde{A}$ without any external reference. Second, GRAND estimates the embedding of each node separately, while REALM estimates all the embeddings jointly. Joint estimation is much more efficient statistically.

\section{Asymptotic Consistency}
\label{sec:consistency}

In this section, we establish asymptotic guarantees for the REALM procedure in Algorithm~\ref{alg:dpmlsm}. Throughout, the dimension $p=d+1$ and the strength parameter $\tau>0$ are fixed while $n\to\infty$. The precise conditions are Assumptions~\ref{ass:realm-model}--\ref{ass:realm-smoothing} in Appendix~\ref{app:realm-proofs}, where the proofs are also given. At a high level, we assume that the latent records follow a regular density on a compact rectangular support, and that the latent space estimator is uniformly consistent, which the estimator of \citet{ma2020universal} satisfies. The conditional distributions in PCR are estimated by kernel smoothing, and we require the bandwidth to be larger than the estimation error of the records, with sufficiently many reference records in each neighborhood.

Let $F$ denote the CDF of the latent records $x_i$ under the latent space model. Recall from Section~\ref{subsec:psr} that if the conditional CDFs were known, PCR would preserve $F$ exactly. In practice, the CDFs are estimated, but we would expect $F$ to be preserved approximately when $n$ is large. The following theorem formalizes this intuition. Let $\tilde x_i$, $i\in[n]$, denote the final latent records in Algorithm~\ref{alg:dpmlsm}, and let
\[
\tilde F_n(t)=\frac1n\sum_{i=1}^n
\mathbf1\{\tilde x_{i1}\le t_1,\ldots,\tilde x_{ip}\le t_p\}
\]
be the empirical CDF of these final records.

\begin{theorem}\label{thm:realm-latent}
Under Assumptions~\ref{ass:realm-model}--\ref{ass:realm-smoothing}, the density-correction loop is well defined and terminates with probability tending to one for any positive stopping tolerance.
The final records satisfy
\begin{align}
\max_{i\in[n]}\sup_{t\in\mathbb R^p}
|\Pr(\tilde x_i\le t)-F(t)|&\longrightarrow0,
\label{eq:realm-marginal}\\
\sup_{t\in\mathbb R^p}|\tilde F_n(t)-F(t)|&\xrightarrow{P}0.
\label{eq:realm-empirical}
\end{align}
\end{theorem}
The probabilities are unconditional and are taken over all sources of randomness, that is, the latent records, the network edges, the model fitting, the data splitting and the PCR noise. Theorem~\ref{thm:realm-latent} indicates that $F$ is recovered in two senses. By \eqref{eq:realm-marginal}, the record released for each node is approximately a draw from $F$, uniformly over the nodes. By \eqref{eq:realm-empirical}, the released records of all nodes together look like a sample from $F$. 

Next, we turn from the latent records to the released network itself. For a fixed connected simple graph $R$ on $r$ labeled vertices, such as a single edge, a V-shape or a triangle, define its normalized motif count in a network $B$ by
\begin{equation}\label{eq:realm-motif}
t_R(B)=\frac{1}{(n)_r}
\sum_{i_1,\ldots,i_r\ \mathrm{distinct}}
\prod_{\{a,b\}\in E(R)}B_{i_ai_b},
\end{equation}
where $(n)_r=n(n-1)\cdots(n-r+1)$ and $n\ge r$. Motif counts of different orders characterize the topological properties of a network at different scales (see \citep{qi2026multivariate}). Under the latent space model, the expected motif count is a smooth functional of the latent distribution $F$, so one would expect that preserving $F$ also preserves the motif counts. The following theorem shows that this is the case for the network released by REALM.

\begin{theorem}\label{thm:realm-moments}
Under Assumptions~\ref{ass:realm-model}--\ref{ass:realm-smoothing}, let $\tilde A$ be the final network released by Algorithm~\ref{alg:dpmlsm}, using any positive tolerance for density correction and fresh conditionally independent Bernoulli draws.
For every fixed connected motif $R$,
\begin{equation}\label{eq:realm-motif-consistency}
|t_R(\tilde A)-t_R(A)|\xrightarrow{P}0.
\end{equation}
\end{theorem}

Theorem~\ref{thm:realm-moments} establishes consistency separately for each fixed motif. For the simplest motif, a single edge, $t_R(\tilde A)$ is the edge density of the released network, and the theorem is expected since the density correction matches the expected edge density of $\tilde A$ to that of $A$ by construction. For higher-order motifs such as the V-shape and the triangle, nothing in Algorithm~\ref{alg:dpmlsm} targets their counts explicitly. Their consistency comes entirely from the preservation of $F$ in Theorem~\ref{thm:realm-latent}, which is the sense in which REALM preserves the network structure as a whole rather than a few prespecified metrics. 

\section{Simulation Experiments}
\label{sec:experiments}

We now compare REALM with four other defense methods in extensive simulations. We first describe the attacks, the defense methods and the evaluation criteria.

\subsection{Implemented Attacks and Defenses}
\label{subsec:suite}

\textit{Attacks.}
We implement the six re-identification attacks reviewed in Section~\ref{subsec:attacks}. They are built on different design ideas and together cover the main types of attacks in the literature.
\begin{itemize}
\item GOAT~\citep{saadeldin2021goat}: a seeded attack that matches the two adjacency matrices directly, by solving a relaxed assignment problem with an optimal-transport solver.
\item OmniMatch-LSM~\citep{qi2025omnimatch}: a seeded attack based on the latent space model. It estimates the latent positions of the nodes in both networks, aligns the two sets of positions using the seeds, and then matches the remaining nodes by linear assignment on the aligned positions.
\item N\&S attack~\citep{narayanan2009deanonymizing}: a seeded attack that iteratively scores candidate node pairs by their already matched neighbors.
\item RoleSim++~\citep{shao2019fast}: a seedless attack that matches nodes by a recursively defined role similarity computed from the surrounding topology.
\item Distance-vector attack~\citep{srivatsa2012deanonymizing}: a seedless attack that pairs the highest-betweenness nodes of the two networks by rank, uses them as landmarks, and matches the remaining nodes by their shortest-path distances to the landmarks.
\item SeedGNN~\citep{yu2023seedgnn}: a seeded attack that propagates the seed correspondences to all nodes with a graph neural network trained for seeded graph matching.
\end{itemize}
All attacks are run with their published configurations. Since four of the six attacks need seeds, the evaluation provides a set of seed nodes. For the two seedless attacks, we remove the seed nodes from both the released and the auxiliary networks and apply the attack to the remaining subgraphs~\citep{fishkind2019seeded}, so that all attacks are evaluated on the same set of unseeded nodes.

\textit{Defenses.}
We compare REALM with the four defenses reviewed in Section~\ref{subsec:defenses}. Each of them is controlled by a single strength parameter, which we denote by $k$ in all four cases.
\begin{itemize}
\item Random edge addition--deletion (Add/Del)~\citep{ying2008randomizing}: in each of $k$ rounds, one existing edge is deleted and one nonedge is added, both chosen uniformly at random.
\item Random-walk rewiring (RW)~\citep{mittal2013preserving}: each edge $(u,v)$ is rewired to $(u,z)$, where $z$ is the endpoint of a random walk of length $k$ starting from $v$.
\item $k$-degree anonymity ($k$-Deg)~\citep{liu2008towards}: the network is edited until every degree value is shared by at least $k$ nodes.
\item Spectrum-preserving edge addition (Spectral)~\citep{ying2008randomizing}: in each of $k$ rounds, a random edge is replaced by an edge chosen to limit the change in the largest eigenvalue of the adjacency matrix and in the second-smallest eigenvalue of the Laplacian.
\end{itemize}

In addition to the four defenses, we report two reference releases. The first one releases $A$ without any change, labeled as ``Raw". The second one applies the same latent-space fitting and regeneration as REALM but skips the PCR step (Steps 3--4 in Algorithm~\ref{alg:dpmlsm}), so the only distortion comes from the model reconstruction, without the randomization, labeled as ``Recon". These two releases serve as baselines for the attack performance on networks without any specifically designed defense. For all defenses, the strength parameters are set as described in Section~\ref{subsec:expsetup}.

\subsection{Evaluation Metrics and Comparison Designs}
\label{subsec:metrics}
\textit{Utility: structure preservation.}
Let $T_i(A)$ be the value of a node-level statistic at node $i$ of the network $A$.
We track five statistics~\citep{liu2025grand} measuring the network topological properties in different aspects.
\begin{itemize}
\item Node degree: logarithm of the number of edges involving node $i$. 
\item V-shape count: $T_i(A) = \binom{\sum_j A_{ij}}{2}$, the number of two-paths centered at node $i$.
\item Triangle count: $T_i(A) = \frac{1}{2}\sum_{j,k} A_{ij}A_{jk}A_{ki}$, the number of triangles through node $i$.
\item Eigenvector centrality: $T_i(A) = v(A)_i$, where $v(A)$ is the eigenvector of the largest eigenvalue (in absolute value) of $A$.
\item Harmonic centrality: $T_i(A) = \sum_{j \neq i} 1/\mathrm{dist}_A(i,j)$, where $\mathrm{dist}_A(i,j)$ is the geodesic distance between nodes $i$ and $j$. If two nodes are not reachable, the distance is counted as $\infty$.
\end{itemize}
For the first three count statistics, we take their logarithm to mitigate the skewness. Each of the five statistics describes the local structure at one node. However, its distribution over all nodes would tell us more about the global topology of the network than a single value of a global statistic. Therefore, we can measure the difference between the distribution of $\{T_i(A)\}_{i=1}^n$ and that of $\{T_i(\tilde{A})\}_{i=1}^n$ as a utility metric for a defense method. In particular, we will use the one-dimensional Wasserstein distance between the two distributions in our evaluation:
\begin{equation}
\label{eq:ws}
W_T(A, \tilde{A}) = \int_0^1 \bigl| F_{T,A}^{-1}(u) - F_{T,\tilde{A}}^{-1}(u) \bigr| \, \mathrm{d}u,
\end{equation}
where $F_{T,A}$ and $F_{T,\tilde{A}}$ are the two empirical cumulative distribution functions.

\textit{Defense performance.}
Let $\mathcal{V}_{\mathrm{eval}}$ denote the matchable node set beyond the seed pairs, and let $n_{\mathrm{eval}}$ be its size.
The true correspondence $\pi^{\ast}$ assigns each node $i \in \mathcal{V}_{\mathrm{eval}}$ of the auxiliary network to its counterpart $\pi^{\ast}(i)$ in the released network, and an attack reports a matching $\hat{\pi}$ over the same nodes.
Re-identification accuracy is the fraction of evaluation nodes matched to their true counterparts,
\begin{equation}
\label{eq:acc}
\mathrm{ACC}(\hat{\pi}) = \frac{1}{n_{\mathrm{eval}}} \sum_{i \in \mathcal{V}_{\mathrm{eval}}} \mathbf{1}\bigl\{\hat{\pi}(i) = \pi^{\ast}(i)\bigr\},
\end{equation}
so higher values indicate stronger re-identification performance of the attack.
In every replication, each attack draws a seed set uniformly at random and uses it against all defense methods.
Note that a random permutation of the node labels gives an expected accuracy $1/n_{\mathrm{eval}}$, which can serve as a chance-level benchmark.

\subsection{Experimental Setup}
\label{subsec:expsetup}
\textit{Networks.}
We generate networks with $n=750$ nodes with expected average degree $30$, from the inner-product latent space model (Definition~\ref{def:lsm}).
The network under protection and the adversary's auxiliary network are generated as a $\rho$-correlated pair (Definition~\ref{def:corr}): the \emph{independent} regime sets $\rho=0$ and the \emph{correlated} regime sets $\rho=0.7$, the harder setting for the data owner. For simplicity (for attacks), $A$ and $A'$ share the same set of nodes and only the correspondence is what attacks want to learn.
The seed budget is $650$ of the $750$ nodes, leaving $n_{\mathrm{eval}}=100$ evaluation nodes and a chance level of $0.01$.

\textit{Implementation and replications.}
REALM fits the inner-product latent space model with latent dimension $d = 2$, matching the dimension of the generating model. OmniMatch-LSM uses the same latent dimension on each network.
All reported values are average numbers over $100$ independent replications. Within each replication, one network pair is generated and shared by all defense--attack combinations.

\textit{Comparison designs.}
For each defense, the strength parameter controls the trade-off between re-identification resistance and structural distortion. We either fix the amount of structural distortion and compare re-identification accuracy, or fix re-identification accuracy and compare the amount of structural distortion.

In the \emph{utility-controlled} design, REALM with $\tau = p$ serves as the anchor, and every competing defense is tuned, on the degree statistic alone, until its utility difference falls within 10\% of the anchor's value, with the relative deviation rounded to the nearest whole percent.

In the \emph{accuracy-controlled} design, the anchor attack is OmniMatch-LSM.
Every defense, including REALM, is calibrated until the accuracy of this attack falls to $0.025$, which we take as the upper limit of tolerable re-identification accuracy.
A setting is accepted when this accuracy falls within $0.005$ of the target.
When no setting falls within this band, we take the setting whose accuracy is closest to the target from above.
With this rule, the distortion never exceeds what is needed to reach the target and is strictly smaller when no setting falls within the band.
For some defenses, the accuracy levels off above the target. When the search detects such a plateau, we use the weakest setting that gives this accuracy, since increasing the strength further only increases the distortion. We evaluate the defense at this lowest attainable accuracy, which we call its accuracy floor, and report it along with the other results.

On the two real networks, we use only the \emph{utility-controlled} design.
Because a data owner does not know in advance which attack will be applied to the released network, calibrating a defense to a prescribed re-identification accuracy is not feasible in practice.
The data owner can, however, control how much the released network differs from the original, which is what we fix in the \emph{utility-controlled} design.
The calibration carries over unchanged, with REALM at $\tau = p$ again as the anchor.

All calibrations are carried out by the same automated search, which applies the rules above without manual tuning, so that the comparison does not depend on favorable parameter choices.
The search evaluates each candidate setting on the first $50$ of the $100$ replications.

\subsection{Results under the Utility-Controlled Design}
\label{subsec:res-utility}

\begin{figure}[!t]
\centering
\includegraphics[width=0.55\textwidth]{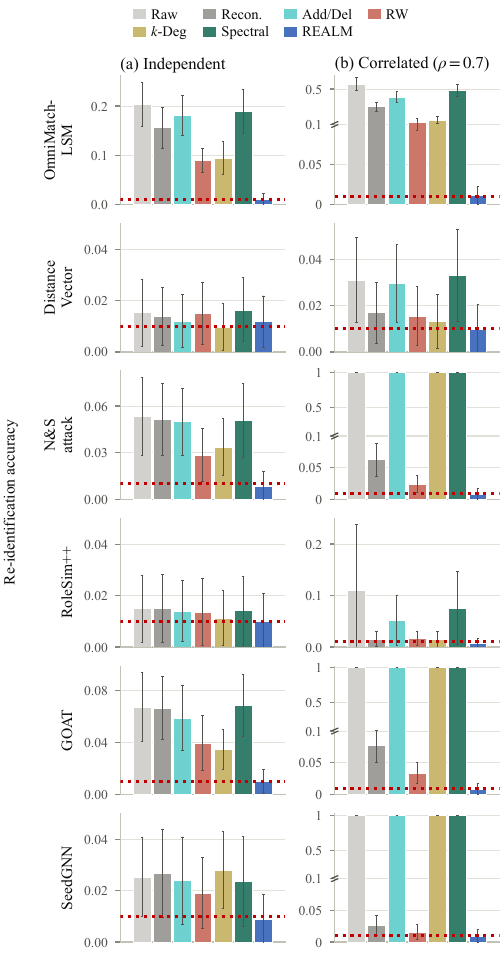}
\caption{
Re-identification accuracy under the utility-controlled design on the synthetic networks, for (a) the independent and (b) the correlated regime.
Each row corresponds to one attack in the suite and each bar to one release strategy. Add/Del, RW, $k$-Deg, and Spectral denote edge addition--deletion, random-walk rewiring, $k$-degree anonymity, spectrum-preserving edge addition. Raw and Recon.\ denote the unprotected release and the reconstruction-only benchmark.
Bars show means over $100$ replications, whiskers show $\pm 1$ standard deviation,  and dotted lines mark the chance level of $0.01$.
Each panel uses its own vertical scale.
Panels with accuracies above $0.3$ use a broken vertical axis, which is linear up to $0.1$ and compressed above that point.
}
\label{fig:res-utility}
\end{figure}

Figure~\ref{fig:res-utility} shows the accuracy of the six attacks against every release strategy under the utility-controlled design, for the independent regime in panel (a) and the correlated regime in panel (b). Recall that all defenses are calibrated to the same degree distortion as REALM, so the figure compares the protection of the methods at the same utility cost (with respect to node degrees). 
The chance level is 0.01 in both regimes.

\textit{Independent regime.} When the auxiliary network shares no edges with the network under protection, the two networks are linked only through the latent positions of the shared nodes. Even without protection, only three attacks can use this information: OmniMatch-LSM reaches 0.20 on the raw release, GOAT 0.07 and the N\&S attack 0.05, while the two seedless attacks and SeedGNN stay within 0.025 of the chance level. The edge-editing defenses do little against these three attacks at the matched utility. Random edge addition--deletion and spectral perturbation leave OmniMatch-LSM at 0.18 and 0.19, essentially its accuracy on the raw release, and $k$-degree anonymity and random-walk rewiring bring it down to about 0.09, which is still nine times the chance level. REALM is the only method that holds all six attacks at the chance level, with accuracies between 0.008 and 0.012. This is expected since editing edges does not change the latent positions that the attacks match, while REALM randomizes them directly.

\textit{Correlated regime.} With $\rho=0.7$, the shared dyads carry the same edges in both networks, and the seeded attacks become much stronger: the N\&S attack, GOAT and SeedGNN re-identify every evaluation node on the raw release, and OmniMatch-LSM reaches 0.55. Random edge addition--deletion and spectral perturbation give no protection at all against the three edge-based attacks, which stay at 1.0, and $k$-degree anonymity reduces OmniMatch-LSM to 0.15 but also leaves the three at 1.0. Random-walk rewiring is the only competing defense that works against all attacks, holding each of them below 0.13, but its accuracy under OmniMatch-LSM (0.13) is still thirteen times the chance level. REALM again holds all six attacks at the chance level, with accuracies between 0.008 and 0.011.

\textit{Reconstruction versus randomization.} The reconstruction-only benchmark shows which part of REALM protects against which attacks. Reconstruction regenerates all edges from the fitted model, so the released network no longer contains the observed edge realization. In the correlated regime, this alone brings the N\&S attack, GOAT and SeedGNN from 1.0 down to below 0.08. However, the fitted latent records are carried into the release unchanged, and the latent-position attack still works: OmniMatch-LSM drops only from 0.55 to 0.30 in the correlated regime and from 0.20 to 0.16 in the independent regime. With the additional PCR step, the accuracy of OmniMatch-LSM drops to the chance level. Reconstruction protects against attacks that match edges, while randomization protects against those that match latent records. We need both steps to reduce the accuracy of every attack to the chance level.

Recall that the utility-controlled calibration only matches the node degree utilities of all defenses, and the other four statistics are not directly controlled. For completeness, Table~\ref{tab:same-util-ws} reports the Wasserstein distances of all five statistics in this design. Matching the node degree keeps most of the other distances comparable to those of REALM. The exceptions are the random walk on the triangle count, and $k$-degree anonymity and spectral perturbation on the eigenvector and harmonic centralities, which are more than twice as far as REALM. REALM has the smallest or nearly the smallest distance on the uncontrolled statistics, except on the eigenvector centrality, where add/delete and the random walk are lower.

\begin{table}[!t]
\renewcommand{\arraystretch}{1.05}
\caption{Wasserstein Distances of the Five Statistics under the Utility-Controlled Design on the Synthetic Networks}
\label{tab:same-util-ws}
\centering
\footnotesize
\setlength{\tabcolsep}{3pt}
\begin{tabular}{@{}lccccc@{}}
\toprule
Statistic & Add/Del & RW & $k$-Deg & Spectral & REALM \\
\midrule
\multicolumn{6}{@{}l}{\emph{(a) Independent regime}} \\
Node degree$^{*}$ & 0.039 & 0.035 & 0.036 & 0.036 & 0.038 \\
 & (0.0003) & (0.0007) & (0.0003) & (0.0004) & (0.0008) \\ \addlinespace[2pt]
V-shape count & 0.084 & 0.077 & 0.076 & 0.075 & 0.083 \\
 & (0.0007) & (0.0014) & (0.0006) & (0.0009) & (0.0018) \\ \addlinespace[2pt]
Triangle count & 0.133 & 0.309 & 0.150 & 0.140 & 0.095 \\
 & (0.0010) & (0.0029) & (0.0019) & (0.0048) & (0.0024) \\ \addlinespace[2pt]
Eigenvector centrality & 0.029 & 0.026 & 0.091 & 0.221 & 0.040 \\
 & (0.0012) & (0.0016) & (0.0027) & (0.0031) & (0.0028) \\ \addlinespace[2pt]
Harmonic centrality & 2.6 & 4.0 & 6.5 & 6.3 & 2.4 \\
 & (0.02) & (0.05) & (0.05) & (0.40) & (0.06) \\
\midrule
\multicolumn{6}{@{}l}{\emph{(b) Correlated regime}} \\
Node degree$^{*}$ & 0.034 & 0.036 & 0.036 & 0.036 & 0.037 \\
 & (0.0003) & (0.0006) & (0.0003) & (0.0004) & (0.0007) \\ \addlinespace[2pt]
V-shape count & 0.072 & 0.078 & 0.077 & 0.076 & 0.080 \\
 & (0.0007) & (0.0014) & (0.0007) & (0.0009) & (0.0016) \\ \addlinespace[2pt]
Triangle count & 0.114 & 0.311 & 0.149 & 0.140 & 0.094 \\
 & (0.0010) & (0.0025) & (0.0019) & (0.0049) & (0.0024) \\ \addlinespace[2pt]
Eigenvector centrality & 0.023 & 0.029 & 0.091 & 0.218 & 0.039 \\
 & (0.0012) & (0.0018) & (0.0024) & (0.0036) & (0.0024) \\ \addlinespace[2pt]
Harmonic centrality & 2.3 & 3.8 & 6.6 & 6.2 & 2.3 \\
 & (0.02) & (0.05) & (0.05) & (0.40) & (0.06) \\
\bottomrule
\end{tabular}
\vspace{2pt}
\parbox{\textwidth}{\footnotesize Means over 100 replications, with standard errors in parentheses. $^{*}$Statistic used in the calibration.}
\end{table}
\subsection{Results under the Accuracy-Controlled Design}
\label{subsec:res-acc}

Under the accuracy-controlled design, every defense is calibrated until the accuracy of the anchor attack, OmniMatch-LSM, falls to 0.025. The methods are thus compared by their utility cost at the same protection against this attack. At the calibrated settings, the accuracy of OmniMatch-LSM lies between 0.021 and 0.029 for every tunable method, within the target band $0.025 \pm 0.005$, except for $k$-degree anonymity. Its accuracy floor is 0.088 and 0.128 in the two regimes, far above the target at every $k$, which shows the limit of its protection. Notice that the calibration only fixes the accuracy of the anchor attack, and the other five attacks are not directly controlled. Table~\ref{tab:same-acc-attacks} reports the accuracy of all six attacks in this design. REALM keeps the five uncontrolled attacks below 0.016 in both regimes,  and the random walk keeps all of them at or below 0.03. The other three methods are different. In the correlated regime, the N\&S attack, GOAT and SeedGNN still reach 0.86 to 0.97 against add/delete and spectral perturbation and 1.0 against $k$-degree anonymity, so matching the anchor attack does not protect these methods from the edge-based attacks.

\begin{table}[!t]
\renewcommand{\arraystretch}{1.05}
\caption{Re-identification Accuracy of the Six Attacks under the Accuracy-Controlled Design on the Synthetic Networks}
\label{tab:same-acc-attacks}
\centering
\footnotesize
\setlength{\tabcolsep}{3pt}
\begin{tabular}{@{}lccccc@{}}
\toprule
Attack & Add/Del & RW & $k$-Deg$^{\dagger}$ & Spectral & REALM \\
\midrule
\multicolumn{6}{@{}l}{\emph{(a) Independent regime}} \\
OmniMatch-LSM$^{*}$ & 0.029 & 0.021 & 0.088 & 0.027 & 0.024 \\
 & (0.0018) & (0.0012) & (0.0026) & (0.0018) & (0.0016) \\ \addlinespace[2pt]
Distance vector & 0.012 & 0.013 & 0.010 & 0.012 & 0.011 \\
 & (0.0011) & (0.0011) & (0.0010) & (0.0011) & (0.0012) \\ \addlinespace[2pt]
N\&S attack & 0.025 & 0.012 & 0.035 & 0.028 & 0.012 \\
 & (0.0016) & (0.0011) & (0.0020) & (0.0018) & (0.0011) \\ \addlinespace[2pt]
RoleSim++ & 0.012 & 0.013 & 0.009 & 0.011 & 0.012 \\
 & (0.0010) & (0.0012) & (0.0010) & (0.0011) & (0.0012) \\ \addlinespace[2pt]
GOAT & 0.032 & 0.019 & 0.039 & 0.051 & 0.015 \\
 & (0.0016) & (0.0016) & (0.0022) & (0.0022) & (0.0012) \\ \addlinespace[2pt]
SeedGNN & 0.020 & 0.011 & 0.027 & 0.026 & 0.012 \\
 & (0.0014) & (0.0010) & (0.0015) & (0.0016) & (0.0010) \\
\midrule
\multicolumn{6}{@{}l}{\emph{(b) Correlated regime}} \\
OmniMatch-LSM$^{*}$ & 0.021 & 0.025 & 0.128 & 0.021 & 0.022 \\
 & (0.0016) & (0.0016) & (0.0033) & (0.0016) & (0.0014) \\ \addlinespace[2pt]
Distance vector & 0.014 & 0.012 & 0.014 & 0.016 & 0.011 \\
 & (0.0010) & (0.0012) & (0.0013) & (0.0013) & (0.0011) \\ \addlinespace[2pt]
N\&S attack & 0.867 & 0.024 & 1.000 & 0.959 & 0.011 \\
 & (0.0051) & (0.0014) & (0.0000) & (0.0030) & (0.0010) \\ \addlinespace[2pt]
RoleSim++ & 0.014 & 0.012 & 0.016 & 0.021 & 0.011 \\
 & (0.0013) & (0.0010) & (0.0017) & (0.0019) & (0.0012) \\ \addlinespace[2pt]
GOAT & 0.906 & 0.030 & 1.000 & 0.973 & 0.015 \\
 & (0.0047) & (0.0017) & (0.0000) & (0.0021) & (0.0010) \\ \addlinespace[2pt]
SeedGNN & 0.858 & 0.020 & 1.000 & 0.933 & 0.013 \\
 & (0.0055) & (0.0012) & (0.0000) & (0.0033) & (0.0011) \\
\bottomrule
\end{tabular}

\vspace{2pt}
\parbox{\textwidth}{\footnotesize Means over 100 replications, with standard errors in parentheses. $^{*}$Attack used in the calibration. $^{\dagger}$Evaluated at its accuracy floor, which lies above the target.}
\end{table}

\begin{figure}[!t]
\centering
\includegraphics[width=0.55\textwidth]{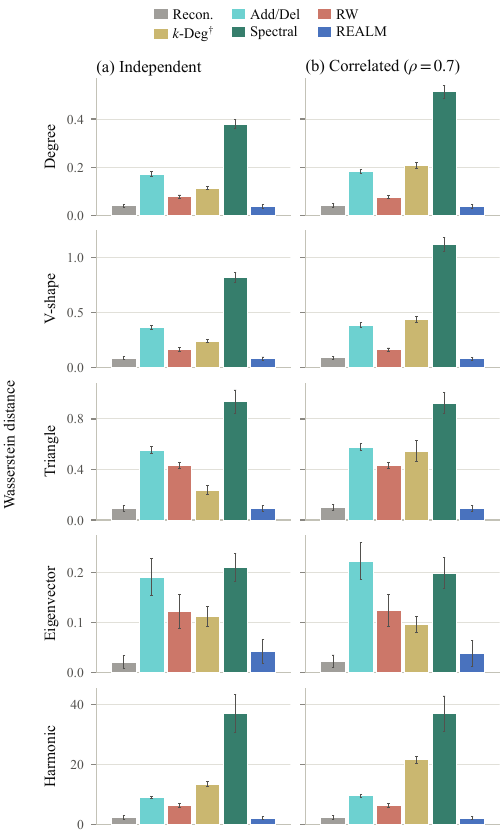}
\caption{
Utility difference under the accuracy-controlled design on the synthetic networks, for (a) the independent and (b) the correlated regime.
Each row corresponds to one node-level statistic, and the two panels of a row share their vertical scale. Each bar shows the mean Wasserstein distance of one release strategy over $100$ replications, with whiskers at $\pm 1$ standard deviation.
$k$-degree anonymity ($\dagger$) cannot reach the target at any $k$ and is evaluated at its accuracy floor, so its distance is understated.
The unprotected release is omitted, since its distance to the original network is zero.
}
\label{fig:res-acc}
\end{figure}

Figure~\ref{fig:res-acc} shows the average Wasserstein distance of the five statistics for each defense method, that is, the structure preservation at the same accuracy of OmniMatch-LSM. REALM has the smallest distance on all five statistics in both regimes. Every other tunable method is at least twice as far from the original network as REALM on every statistic. Moreover, on four of the five statistics, REALM stays close to the reconstruction-only benchmark, which, as shown under the utility-controlled design, gives much weaker protection. The only exception is the eigenvector centrality, where the distance of REALM is about twice that of the benchmark but still below every competing method.

\section{Protection Evaluation on Real-World Networks}
\label{subsec:res-real}
We now evaluate the proposed method on two real-world datasets.
The first one is the Caltech Facebook network~\citep{traud2012social}, restricted to its largest connected component of $n=762$ nodes with average degree about $44$.
The released network is a protected copy, and the auxiliary network is the original network itself, so the adversary has an exact unprotected copy of the target network. This is not a realistic setting, since it gives the adversary a huge advantage. We include it as the most challenging scenario for the data owner.
To examine the effect of the seed budget, we use two budgets of $250$ and $650$ pairs (about one third and $85\%$ of the nodes), leaving $512$ and $112$ evaluation nodes with chance levels of about $0.002$ and $0.009$.

The second dataset is a Foursquare--Twitter pair~\citep{zhang2015integrated}, restricted to the joint largest connected component of $n = 1{,}415$ users who have linked accounts on both platforms. The Foursquare network has an average degree of about $10$ and the Twitter network has an average degree of about $25$. The Foursquare network is protected and released, and the Twitter network serves as the auxiliary network. The auxiliary information thus comes from a different platform, which is a more realistic attack scenario.
We again use two seed budgets of $450$ and $1{,}200$ pairs (about one third and $85\%$ of the nodes), leaving $965$ and $215$ evaluation nodes with chance levels of about $0.001$ and $0.005$.

For both datasets, we choose the latent dimension $d$ of REALM by the reconstruction quality. We compare the network released by the reconstruction-only benchmark with the original network on the five distances of Section~\ref{subsec:metrics}, and pick a value of $d$ at which all five distances remain small. This is also the way we recommend tuning $d$ in practice, since it directly targets the structure preservation. The tuning gives $d = 20$ for the Caltech data and $d = 12$ for the Foursquare--Twitter data.

\begin{figure}[!t]
\centering
\includegraphics[width=0.55\textwidth]{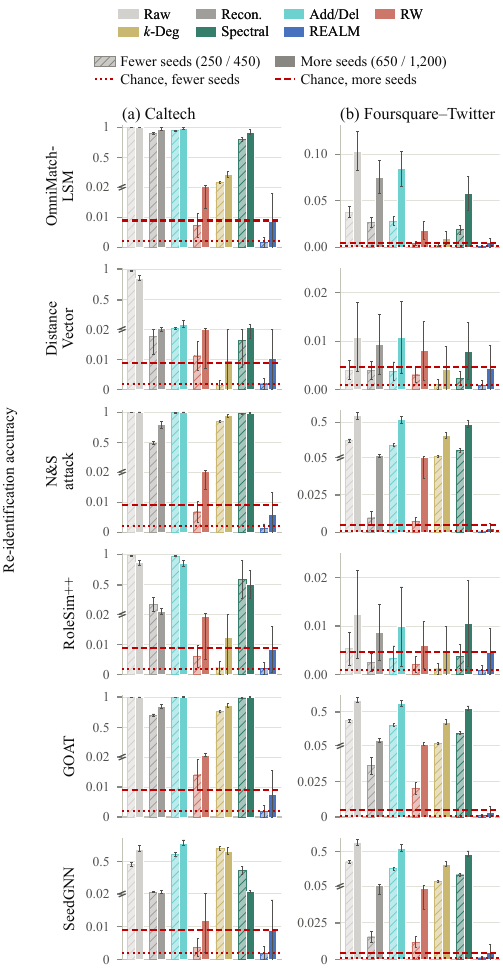}
\caption{Re-identification accuracy under the utility-controlled design on the two real datasets: (a) the Caltech data, where the adversary's auxiliary network is the original network itself (the worst case), and (b) the Foursquare--Twitter pair, where the auxiliary network comes from a different platform.
Each row corresponds to one attack, and each release strategy has two bars: the left (hatched) bar for the smaller seed budget and the right bar for the larger seed budget.
Dotted and dashed lines mark the chance levels of the two seed budgets. Bars show means over $100$ runs of each mechanism on the fixed network pair, and whiskers show $\pm 1$ standard deviation.}
\label{fig:res-real}
\end{figure}

We evaluate the methods under the utility-controlled design.
Figure~\ref{fig:res-real} reports the re-identification accuracy on the two real datasets, Caltech in panel (a) and Foursquare--Twitter in panel (b), with the same layout as Figure~\ref{fig:res-utility}.
Caltech is the worst case for the data owner, since the adversary matches the released network against an exact unprotected copy. Without protection, every attack except SeedGNN reaches an accuracy of at least $0.86$ with either seed budget, and SeedGNN reaches $0.46$ with the smaller budget and $0.69$ with the larger one.
Reconstruction alone is not enough in this case. Against the reconstruction-only benchmark, OmniMatch-LSM, GOAT and the N\&S attack all keep a high accuracy.
REALM is the only defense method that reduces all six attacks to the chance level for both seed budgets. The accuracy of every attack is at most $0.002$ for the smaller seed budget and at most $0.011$ for the larger one.

None of the other defense methods reduces all six attacks to the chance level.
Add/delete and spectral perturbation are ineffective against the N\&S attack and GOAT, and $k$-degree anonymity is also ineffective against the N\&S attack, GOAT and SeedGNN. The random walk has no setting inside the calibration band on the Caltech data, so we use $k=2$, at which its degree distance is $273\%$ above that of REALM. Even with this much weaker utility requirement, the random walk still leaves every attack above the chance level, by up to seven times for the smaller seed budget.

On the Foursquare--Twitter data, the re-identification accuracy is lower overall. Still, without protection, SeedGNN, GOAT and the N\&S attack reach $0.26$--$0.38$ with the smaller seed budget and $0.58$--$0.66$ with the larger one, while the two seedless attacks are weaker.
REALM again reduces all six attacks to the chance level for both seed budgets. None of the other methods does so for either seed budget.

\begin{table}[!t]
\renewcommand{\arraystretch}{1.05}
\caption{Wasserstein Distances of the Five Statistics under the Utility-controlled Design on the Real Datasets}
\label{tab:real-ws}
\centering
\footnotesize
\setlength{\tabcolsep}{3pt}
\begin{tabular}{@{}lccccc@{}}
\toprule
Statistic & Add/Del & RW & $k$-Deg & Spectral & REALM \\
\midrule
\multicolumn{6}{@{}l}{\emph{(a) Caltech}} \\
Node degree$^{*}$ & 0.096 & 0.337$^{\dagger}$ & 0.092 & 0.098 & 0.090 \\
 & (0.0004) & (0.0006) & (0.0000) & (0.0003) & (0.0016) \\ \addlinespace[2pt]
V-shape count & 0.214 & 0.735 & 0.203 & 0.191 & 0.172 \\
 & (0.0009) & (0.0014) & (0.0000) & (0.0004) & (0.0034) \\ \addlinespace[2pt]
Triangle count & 0.110 & 1.051 & 0.319 & 0.141 & 0.266 \\
 & (0.0006) & (0.0017) & (0.0012) & (0.0006) & (0.0030) \\ \addlinespace[2pt]
Eigenvector centrality & 0.006 & 0.103 & 0.040 & 0.086 & 0.025 \\
 & (0.0002) & (0.0017) & (0.0002) & (0.0001) & (0.0010) \\ \addlinespace[2pt]
Harmonic centrality & 6.1 & 24.6 & 13.4 & 22.4 & 8.0 \\
 & (0.03) & (0.05) & (0.07) & (0.06) & (0.14) \\
\midrule
\multicolumn{6}{@{}l}{\emph{(b) Foursquare--Twitter}} \\
Node degree$^{*}$ & 0.128 & 0.122 & 0.127 & 0.143 & 0.128 \\
 & (0.0004) & (0.0007) & (0.0000) & (0.0004) & (0.0022) \\ \addlinespace[2pt]
V-shape count & 0.277 & 0.276 & 0.281 & 0.266 & 0.154 \\
 & (0.0009) & (0.0016) & (0.0000) & (0.0007) & (0.0040) \\ \addlinespace[2pt]
Triangle count & 0.175 & 0.656 & 0.367 & 0.141 & 0.085 \\
 & (0.0010) & (0.0019) & (0.0025) & (0.0014) & (0.0033) \\ \addlinespace[2pt]
Eigenvector centrality & 0.006 & 0.026 & 0.022 & 0.043 & 0.027 \\
 & (0.0001) & (0.0003) & (0.0001) & (0.0001) & (0.0009) \\ \addlinespace[2pt]
Harmonic centrality & 7.5 & 7.5 & 38.5 & 29.0 & 57.8 \\
 & (0.06) & (0.08) & (0.35) & (0.16) & (0.79) \\
\bottomrule
\end{tabular}
\vspace{2pt}
\parbox{\textwidth}{\footnotesize Means over 100 replications, with standard errors in parentheses. The released networks, and hence the distances, are the same under both seed budgets. $^{*}$Statistic used in the calibration. $^{\dagger}$Outside the calibration band (see the text). 
}
\end{table}

Table~\ref{tab:real-ws} reports the Wasserstein distances of all five statistics on the two real datasets.
Recall that the calibration matches the node degree only. Leaving aside the random walk on the Caltech data, which has no setting inside the calibration band, the other statistics of the competing methods are in the same range as those of REALM. Thus, at comparable levels of utility, REALM gives better protection against all six attacks.

\section{Conclusion}
\label{sec:conclusion}
We have studied the release of network data under re-identification attacks and proposed REALM, a defense that brings the accuracy of the existing re-identification attacks in our study down to the chance level. Instead of editing the observed edges, REALM perturbs the network in its latent space. REALM first fits a latent space model to the observed network. For each half of the nodes, it uses the latent distribution estimated from the other half to randomize the estimated latent positions on the probability scale. It then corrects the density and regenerates the network for release. We show that, under a correctly specified model, the released network retains the structural properties of the original network asymptotically. In simulation studies and on two real networks, REALM is the only method that reduces all six attacks to the chance level at the same utility cost as the competing defenses, and it changes the network the least at the same re-identification accuracy.

There are two directions for future work. REALM is currently designed for static networks. Extending it to directed or weighted networks is not difficult, while dynamic networks over time and multi-layer networks \citep{sewell2015latent, lee2026nonparametric,zhang2020flexible,kagan2025latent} can involve nontrivial work. Such extensions, however, would largely expand the coverage of the defense. Another direction is to combine REALM with defenses for other data types, such as node or edge attributes on networks \citep{li2020high,lunde2025conformal}, since adversaries may use several data types at the same time. How REALM can be extended to such more general data structures and the threats they bring is an important question for future research.

\bibliographystyle{abbrvnat}
\bibliography{references}

\begin{thebibliography}{57}
\providecommand{\natexlab}[1]{#1}
\providecommand{\url}[1]{\texttt{#1}}
\expandafter\ifx\csname urlstyle\endcsname\relax
  \providecommand{\doi}[1]{doi: #1}\else
  \providecommand{\doi}{doi: \begingroup \urlstyle{rm}\Url}\fi

\bibitem[Backstrom et~al.(2007)Backstrom, Dwork, and
  Kleinberg]{backstrom2007wherefore}
L.~Backstrom, C.~Dwork, and J.~Kleinberg.
\newblock Wherefore art thou {R3579X}? anonymized social networks, hidden
  patterns, and structural steganography.
\newblock In \emph{Proceedings of the 16th International Conference on World
  Wide Web}, pages 181--190, 2007.
\newblock \doi{10.1145/1242572.1242598}.

\bibitem[Bi and Shen(2023)]{bi2023distribution}
X.~Bi and X.~Shen.
\newblock Distribution-invariant differential privacy.
\newblock \emph{Journal of Econometrics}, 235\penalty0 (2):\penalty0 444--453,
  2023.
\newblock \doi{10.1016/j.jeconom.2022.05.004}.

\bibitem[Bonchi et~al.(2011)Bonchi, Gionis, and Tassa]{bonchi2011identity}
F.~Bonchi, A.~Gionis, and T.~Tassa.
\newblock Identity obfuscation in graphs through the information theoretic
  lens.
\newblock In \emph{Proceedings of the 27th IEEE International Conference on
  Data Engineering}, pages 924--935, 2011.
\newblock \doi{10.1109/ICDE.2011.5767905}.

\bibitem[Boucheron et~al.(2013)Boucheron, Lugosi, and
  Massart]{boucheron2013concentration}
S.~Boucheron, G.~Lugosi, and P.~Massart.
\newblock \emph{Concentration Inequalities: A Nonasymptotic Theory of
  Independence}.
\newblock Oxford University Press, Oxford, 2013.

\bibitem[Casas-Roma et~al.(2017)Casas-Roma, Herrera-Joancomart{\'\i}, and
  Torra]{casasroma2017survey}
J.~Casas-Roma, J.~Herrera-Joancomart{\'\i}, and V.~Torra.
\newblock A survey of graph-modification techniques for privacy-preserving on
  networks.
\newblock \emph{Artificial Intelligence Review}, 47\penalty0 (3):\penalty0
  341--366, 2017.
\newblock \doi{10.1007/s10462-016-9484-8}.

\bibitem[Chen and Lei(2018)]{chen2018network}
K.~Chen and J.~Lei.
\newblock Network cross-validation for determining the number of communities in
  network data.
\newblock \emph{Journal of the American Statistical Association}, 113\penalty0
  (521):\penalty0 241--251, 2018.

\bibitem[Davison and Austern(2023)]{davison2023asymptotics}
A.~Davison and M.~Austern.
\newblock Asymptotics of network embeddings learned via subsampling.
\newblock \emph{Journal of Machine Learning Research}, 24\penalty0
  (138):\penalty0 1--120, 2023.

\bibitem[Dwork et~al.(2006)Dwork, McSherry, Nissim, and
  Smith]{dwork2006calibrating}
C.~Dwork, F.~McSherry, K.~Nissim, and A.~Smith.
\newblock Calibrating noise to sensitivity in private data analysis.
\newblock In \emph{Theory of Cryptography Conference}, volume 3876 of
  \emph{Lecture Notes in Computer Science}, pages 265--284, 2006.
\newblock \doi{10.1007/11681878_14}.

\bibitem[Fiori et~al.(2023)Fiori, Marenco, Larroca, Bermolen, and
  Mateos]{fiori2023gradient}
M.~Fiori, B.~Marenco, F.~Larroca, P.~Bermolen, and G.~Mateos.
\newblock Gradient-based spectral embeddings of random dot product graphs.
\newblock \emph{IEEE Transactions on Signal and Information Processing over
  Networks}, 10:\penalty0 1--16, 2023.

\bibitem[Fishkind et~al.(2019)Fishkind, Adali, Patsolic, Meng, Singh, Lyzinski,
  and Priebe]{fishkind2019seeded}
D.~E. Fishkind, S.~Adali, H.~G. Patsolic, L.~Meng, D.~Singh, V.~Lyzinski, and
  C.~E. Priebe.
\newblock Seeded graph matching.
\newblock \emph{Pattern Recognition}, 87:\penalty0 203--215, 2019.
\newblock \doi{10.1016/j.patcog.2018.09.014}.

\bibitem[Hay et~al.(2007)Hay, Miklau, Jensen, Weis, and
  Srivastava]{hay2007anonymizing}
M.~Hay, G.~Miklau, D.~Jensen, P.~Weis, and S.~Srivastava.
\newblock Anonymizing social networks.
\newblock Technical Report 07-19, University of Massachusetts Amherst, 2007.

\bibitem[Hay et~al.(2008)Hay, Miklau, Jensen, Towsley, and
  Weis]{hay2008resisting}
M.~Hay, G.~Miklau, D.~Jensen, D.~Towsley, and P.~Weis.
\newblock Resisting structural re-identification in anonymized social networks.
\newblock \emph{Proceedings of the VLDB Endowment}, 1\penalty0 (1):\penalty0
  102--114, 2008.

\bibitem[Helleringer and Kohler(2007)]{helleringer2007sexual}
S.~Helleringer and H.-P. Kohler.
\newblock Sexual network structure and the spread of {HIV} in {Africa}:
  Evidence from {Likoma Island}, {Malawi}.
\newblock \emph{AIDS}, 21\penalty0 (17):\penalty0 2323--2332, 2007.
\newblock \doi{10.1097/QAD.0b013e328285df98}.

\bibitem[Hoff et~al.(2002)Hoff, Raftery, and Handcock]{hoff2002latent}
P.~D. Hoff, A.~E. Raftery, and M.~S. Handcock.
\newblock Latent space approaches to social network analysis.
\newblock \emph{Journal of the American Statistical Association}, 97\penalty0
  (460):\penalty0 1090--1098, 2002.
\newblock \doi{10.1198/016214502388618906}.

\bibitem[Ji et~al.(2015)Ji, Li, Mittal, Hu, and Beyah]{ji2015secgraph}
S.~Ji, W.~Li, P.~Mittal, X.~Hu, and R.~Beyah.
\newblock {SecGraph}: A uniform and open-source evaluation system for graph
  data anonymization and de-anonymization.
\newblock In \emph{Proceedings of the 24th USENIX Security Symposium}, pages
  303--318, 2015.

\bibitem[Ji et~al.(2017)Ji, Mittal, and Beyah]{ji2017graph}
S.~Ji, P.~Mittal, and R.~Beyah.
\newblock Graph data anonymization, de-anonymization attacks, and
  de-anonymizability quantification: A survey.
\newblock \emph{IEEE Communications Surveys \& Tutorials}, 19\penalty0
  (2):\penalty0 1305--1326, 2017.

\bibitem[Jin et~al.(2011)Jin, Lee, and Hong]{jin2011rolesim}
R.~Jin, V.~E. Lee, and H.~Hong.
\newblock Axiomatic ranking of network role similarity.
\newblock In \emph{Proceedings of the 17th ACM SIGKDD International Conference
  on Knowledge Discovery and Data Mining}, pages 922--930, 2011.
\newblock \doi{10.1145/2020408.2020561}.

\bibitem[Kagan et~al.(2025)Kagan, MacDonald, Levina, and Zhu]{kagan2025latent}
A.~Kagan, P.~W. MacDonald, E.~Levina, and J.~Zhu.
\newblock Latent space models for grouped multiplex networks.
\newblock \emph{arXiv preprint arXiv:2511.11086}, 2025.

\bibitem[Kong et~al.(2013)Kong, Zhang, and Yu]{kong2013inferring}
X.~Kong, J.~Zhang, and P.~S. Yu.
\newblock Inferring anchor links across multiple heterogeneous social networks.
\newblock In \emph{Proceedings of the 22nd ACM International Conference on
  Information and Knowledge Management}, pages 179--188, 2013.
\newblock \doi{10.1145/2505515.2505531}.

\bibitem[Lee et~al.(2026)Lee, Li, and Rothman]{lee2026nonparametric}
J.~Lee, T.~Li, and A.~J. Rothman.
\newblock Nonparametric estimation of time-varying network connections by
  multi-stage smoothing.
\newblock \emph{arXiv preprint arXiv:2605.06862}, 2026.

\bibitem[Li et~al.(2025)Li, Wu, Cui, Xu, and Zhu]{li2023statistical}
J.~Li, S.~Wu, C.~Cui, G.~Xu, and J.~Zhu.
\newblock Statistical inference on latent space models for network data.
\newblock \emph{arXiv preprint arXiv:2312.06605v3}, 2025.
\newblock URL \url{https://arxiv.org/abs/2312.06605v3}.

\bibitem[Li et~al.(2020)Li, Qian, Levina, and Zhu]{li2020high}
T.~Li, C.~Qian, E.~Levina, and J.~Zhu.
\newblock High-dimensional gaussian graphical models on network-linked data.
\newblock \emph{Journal of Machine Learning Research}, 21\penalty0
  (74):\penalty0 1--45, 2020.

\bibitem[Liu and Terzi(2008)]{liu2008towards}
K.~Liu and E.~Terzi.
\newblock Towards identity anonymization on graphs.
\newblock In \emph{Proceedings of the 2008 ACM SIGMOD International Conference
  on Management of Data}, pages 93--106, 2008.
\newblock \doi{10.1145/1376616.1376629}.

\bibitem[Liu et~al.(2025)Liu, Bi, and Li]{liu2025grand}
S.~Liu, X.~Bi, and T.~Li.
\newblock {GRAND}: Graph release with assured node differential privacy.
\newblock \emph{arXiv preprint arXiv:2507.00402}, 2025.

\bibitem[Lunde et~al.(2025)Lunde, Levina, and Zhu]{lunde2025conformal}
R.~Lunde, E.~Levina, and J.~Zhu.
\newblock Conformal prediction for network-assisted regression.
\newblock \emph{Journal of the American Statistical Association}, 120\penalty0
  (551):\penalty0 1633--1644, 2025.

\bibitem[Lyzinski et~al.(2014)Lyzinski, Fishkind, and
  Priebe]{lyzinski2014seeded}
V.~Lyzinski, D.~E. Fishkind, and C.~E. Priebe.
\newblock Seeded graph matching for correlated {Erd\H{o}s}--{R\'enyi} graphs.
\newblock \emph{Journal of Machine Learning Research}, 15\penalty0
  (108):\penalty0 3693--3720, 2014.

\bibitem[Lyzinski et~al.(2016)Lyzinski, Fishkind, Fiori, Vogelstein, Priebe,
  and Sapiro]{lyzinski2016relax}
V.~Lyzinski, D.~E. Fishkind, M.~Fiori, J.~T. Vogelstein, C.~E. Priebe, and
  G.~Sapiro.
\newblock Graph matching: Relax at your own risk.
\newblock \emph{IEEE Transactions on Pattern Analysis and Machine
  Intelligence}, 38\penalty0 (1):\penalty0 60--73, 2016.
\newblock \doi{10.1109/TPAMI.2015.2424894}.

\bibitem[Ma et~al.(2020)Ma, Ma, and Yuan]{ma2020universal}
Z.~Ma, Z.~Ma, and H.~Yuan.
\newblock Universal latent space model fitting for large networks with edge
  covariates.
\newblock \emph{Journal of Machine Learning Research}, 21\penalty0
  (4):\penalty0 1--67, 2020.

\bibitem[Marcus et~al.(2023)Marcus, Berner, Hadaya, and
  Hurst]{marcus2023anonymity}
K.~Marcus, D.~Berner, K.~Hadaya, and S.~Hurst.
\newblock Anonymity in kidney paired donation: A systematic review of reasons.
\newblock \emph{Transplant International}, 36:\penalty0 10913, 2023.
\newblock \doi{10.3389/ti.2023.10913}.

\bibitem[Marenco et~al.(2022)Marenco, Bermolen, Fiori, Larroca, and
  Mateos]{marenco2022online}
B.~Marenco, P.~Bermolen, M.~Fiori, F.~Larroca, and G.~Mateos.
\newblock Online change point detection for weighted and directed random dot
  product graphs.
\newblock \emph{IEEE Transactions on Signal and Information Processing over
  Networks}, 8:\penalty0 144--159, 2022.

\bibitem[McLevey et~al.(2023)McLevey, Carrington, and Scott]{mclevey2023sage}
J.~McLevey, P.~J. Carrington, and J.~Scott.
\newblock The sage handbook of social network analysis.
\newblock 2023.

\bibitem[Mittal et~al.(2013)Mittal, Papamanthou, and
  Song]{mittal2013preserving}
P.~Mittal, C.~Papamanthou, and D.~Song.
\newblock Preserving link privacy in social network based systems.
\newblock In \emph{Proceedings of the 20th Network and Distributed System
  Security Symposium (NDSS)}, 2013.

\bibitem[Narayanan and Shmatikov(2009)]{narayanan2009deanonymizing}
A.~Narayanan and V.~Shmatikov.
\newblock De-anonymizing social networks.
\newblock In \emph{Proceedings of the 30th IEEE Symposium on Security and
  Privacy}, pages 173--187, 2009.
\newblock \doi{10.1109/SP.2009.22}.

\bibitem[Navarro and Segarra(2022)]{navarro2022joint}
M.~Navarro and S.~Segarra.
\newblock Joint network topology inference via a shared graphon model.
\newblock \emph{IEEE Transactions on Signal Processing}, 70:\penalty0
  5549--5563, 2022.

\bibitem[Pantazis et~al.(2022)Pantazis, Athreya, Arroyo, Frost, Hill, and
  Lyzinski]{pantazis2022importance}
K.~Pantazis, A.~Athreya, J.~Arroyo, W.~N. Frost, E.~S. Hill, and V.~Lyzinski.
\newblock The importance of being correlated: Implications of dependence in
  joint spectral inference across multiple networks.
\newblock \emph{Journal of Machine Learning Research}, 23\penalty0
  (141):\penalty0 1--77, 2022.

\bibitem[Park et~al.(2023)Park, Tran, Shin, and Cao]{park2023gradalign}
J.-D. Park, C.~Tran, W.-Y. Shin, and X.~Cao.
\newblock On the power of gradual network alignment using dual-perception
  similarities.
\newblock \emph{IEEE Transactions on Pattern Analysis and Machine
  Intelligence}, 45\penalty0 (12):\penalty0 15292--15307, 2023.
\newblock \doi{10.1109/TPAMI.2023.3300877}.

\bibitem[Pedarsani and Grossglauser(2011)]{pedarsani2011privacy}
P.~Pedarsani and M.~Grossglauser.
\newblock On the privacy of anonymized networks.
\newblock In \emph{Proceedings of the 17th ACM SIGKDD International Conference
  on Knowledge Discovery and Data Mining}, pages 1235--1243, 2011.
\newblock \doi{10.1145/2020408.2020596}.

\bibitem[Qi et~al.(2026)Qi, Hua, Li, and Zhou]{qi2026multivariate}
M.~Qi, C.-W. Hua, T.~Li, and W.~Zhou.
\newblock Multivariate inference of network moments by subsampling.
\newblock \emph{Biometrika}, page asag077, 2026.

\bibitem[Qi et~al.(2025)Qi, Andersson, Viechnicki, and
  Lyzinski]{qi2025omnimatch}
T.~Qi, V.~Andersson, P.~Viechnicki, and V.~Lyzinski.
\newblock Asymptotically perfect seeded graph matching without edge correlation
  (and applications to inference).
\newblock \emph{arXiv preprint arXiv:2506.02825}, 2025.

\bibitem[Roth et~al.(2004)Roth, S{\"o}nmez, and {\"U}nver]{roth2004kidney}
A.~E. Roth, T.~S{\"o}nmez, and M.~U. {\"U}nver.
\newblock Kidney exchange.
\newblock \emph{The Quarterly Journal of Economics}, 119\penalty0 (2):\penalty0
  457--488, 2004.
\newblock \doi{10.1162/0033553041382157}.

\bibitem[Saad-Eldin et~al.(2021)Saad-Eldin, Pedigo, Priebe, and
  Vogelstein]{saadeldin2021goat}
A.~Saad-Eldin, B.~D. Pedigo, C.~E. Priebe, and J.~T. Vogelstein.
\newblock Graph matching via optimal transport.
\newblock \emph{arXiv preprint arXiv:2111.05366}, 2021.

\bibitem[Samarati(2001)]{samarati2001protecting}
P.~Samarati.
\newblock Protecting respondents' identities in microdata release.
\newblock \emph{IEEE Transactions on Knowledge and Data Engineering},
  13\penalty0 (6):\penalty0 1010--1027, 2001.
\newblock \doi{10.1109/69.971193}.

\bibitem[Saxena and Chandra(2024)]{saxena2024survey}
S.~Saxena and J.~Chandra.
\newblock A survey on network alignment: Approaches, applications and future
  directions.
\newblock In \emph{Proceedings of the 33rd International Joint Conference on
  Artificial Intelligence}, pages 8216--8224, 2024.
\newblock \doi{10.24963/ijcai.2024/908}.

\bibitem[Sewell and Chen(2015)]{sewell2015latent}
D.~K. Sewell and Y.~Chen.
\newblock Latent space models for dynamic networks.
\newblock \emph{Journal of the american statistical association}, 110\penalty0
  (512):\penalty0 1646--1657, 2015.

\bibitem[Shao et~al.(2019)Shao, Liu, Shi, Zhang, and Cui]{shao2019fast}
Y.~Shao, J.~Liu, S.~Shi, Y.~Zhang, and B.~Cui.
\newblock Fast de-anonymization of social networks with structural information.
\newblock \emph{Data Science and Engineering}, 4\penalty0 (1):\penalty0 76--92,
  2019.
\newblock \doi{10.1007/s41019-019-0086-8}.

\bibitem[Shu et~al.(2017)Shu, Wang, Tang, Zafarani, and Liu]{shu2017user}
K.~Shu, S.~Wang, J.~Tang, R.~Zafarani, and H.~Liu.
\newblock User identity linkage across online social networks: A review.
\newblock \emph{ACM SIGKDD Explorations Newsletter}, 18\penalty0 (2):\penalty0
  5--17, 2017.
\newblock \doi{10.1145/3068777.3068781}.

\bibitem[Skitsas et~al.(2023)Skitsas, Orlowski, Hermanns, Mottin, and
  Karras]{skitsas2023comprehensive}
K.~Skitsas, K.~Orlowski, J.~Hermanns, D.~Mottin, and P.~Karras.
\newblock Comprehensive evaluation of algorithms for unrestricted graph
  alignment.
\newblock In \emph{Proceedings of the 26th International Conference on
  Extending Database Technology (EDBT)}, pages 260--272, 2023.
\newblock \doi{10.48786/edbt.2023.21}.

\bibitem[Srivatsa and Hicks(2012)]{srivatsa2012deanonymizing}
M.~Srivatsa and M.~Hicks.
\newblock Deanonymizing mobility traces: Using social network as a
  side-channel.
\newblock In \emph{Proceedings of the 2012 ACM Conference on Computer and
  Communications Security}, pages 628--637, 2012.
\newblock \doi{10.1145/2382196.2382262}.

\bibitem[Sweeney(2002)]{sweeney2002kanonymity}
L.~Sweeney.
\newblock k-anonymity: A model for protecting privacy.
\newblock \emph{International Journal of Uncertainty, Fuzziness and
  Knowledge-Based Systems}, 10\penalty0 (5):\penalty0 557--570, 2002.
\newblock \doi{10.1142/S0218488502001648}.

\bibitem[Traud et~al.(2012)Traud, Mucha, and Porter]{traud2012social}
A.~L. Traud, P.~J. Mucha, and M.~A. Porter.
\newblock Social structure of {Facebook} networks.
\newblock \emph{Physica A: Statistical Mechanics and its Applications},
  391\penalty0 (16):\penalty0 4165--4180, 2012.
\newblock \doi{10.1016/j.physa.2011.12.021}.

\bibitem[Wang et~al.(2022)Wang, Yan, and Yang]{wang2022neural}
R.~Wang, J.~Yan, and X.~Yang.
\newblock Neural graph matching network: Learning {Lawler}'s quadratic
  assignment problem with extension to hypergraph and multiple-graph matching.
\newblock \emph{IEEE Transactions on Pattern Analysis and Machine
  Intelligence}, 44\penalty0 (9):\penalty0 5261--5279, 2022.

\bibitem[Ying and Wu(2008)]{ying2008randomizing}
X.~Ying and X.~Wu.
\newblock Randomizing social networks: A spectrum preserving approach.
\newblock In \emph{Proceedings of the 2008 SIAM International Conference on
  Data Mining}, pages 739--750, 2008.
\newblock \doi{10.1137/1.9781611972788.67}.

\bibitem[Ying et~al.(2009)Ying, Pan, Wu, and Guo]{ying2009comparisons}
X.~Ying, K.~Pan, X.~Wu, and L.~Guo.
\newblock Comparisons of randomization and $k$-degree anonymization schemes for
  privacy preserving social network publishing.
\newblock In \emph{Proceedings of the 3rd Workshop on Social Network Mining and
  Analysis}, page 10:1–10:10, 2009.
\newblock \doi{10.1145/1731011.1731021}.

\bibitem[Yu et~al.(2023)Yu, Xu, and Lin]{yu2023seedgnn}
L.~Yu, J.~Xu, and X.~Lin.
\newblock {SeedGNN}: Graph neural network for supervised seeded graph matching.
\newblock In \emph{Proceedings of the 40th International Conference on Machine
  Learning}, volume 202 of \emph{PMLR}, pages 40390--40411, 2023.

\bibitem[Zhang and Yu(2015)]{zhang2015integrated}
J.~Zhang and P.~S. Yu.
\newblock Integrated anchor and social link predictions across social networks.
\newblock In \emph{Proceedings of the 24th International Joint Conference on
  Artificial Intelligence}, pages 2125--2131, 2015.

\bibitem[Zhang et~al.(2020)Zhang, Xue, and Zhu]{zhang2020flexible}
X.~Zhang, S.~Xue, and J.~Zhu.
\newblock A flexible latent space model for multilayer networks.
\newblock In \emph{International conference on machine learning}, pages
  11288--11297. PMLR, 2020.

\bibitem[Zhou and De~la Torre(2016)]{zhou2016factorized}
F.~Zhou and F.~De~la Torre.
\newblock Factorized graph matching.
\newblock \emph{IEEE Transactions on Pattern Analysis and Machine
  Intelligence}, 38\penalty0 (9):\penalty0 1774--1789, 2016.

\end{thebibliography}

\clearpage
\appendix

\section{Technical Conditions and Proofs}
\label{app:realm-proofs}

In this section, we state the assumptions and give the proofs for Section~\ref{sec:consistency}.
The records are fitted jointly, so the estimated records are dependent, and the dependence also crosses the two groups.
Instead of assuming independence of the fitted records, we compare the perturbed records with an oracle transformation of the true records that uses the same randomization noise.

\subsection{Assumptions and Distribution Estimation}
\label{subsec:consistency-assumptions}

Throughout this appendix, $p=d+1$ is fixed and $n\to\infty$.
Let $S_1=S$ and $S_2=S'$ denote the two groups in Algorithm~\ref{alg:dpmlsm}.
We write $F_j(t\mid u)$ for the conditional CDF of coordinate $j$ given the preceding coordinates $u$, with empty conditioning when $j=1$, and $Q_j(v\mid u)$ for its quantile function.
Following \citet[Remark 1]{liu2025grand}, we express latent positions in a common identifying coordinate system and suppress the admissible orthogonal transformation from the notation.
The distribution $F$, its support, and the records used by PCR are all understood in this fixed population coordinate system.
The sample identification needed to justify the likelihood estimation is discussed after Assumption~\ref{ass:realm-embedding}.

\begin{assumption}[Model and randomization]\label{ass:realm-model}
The network follows \eqref{eq:lsm}--\eqref{eq:w}.
The split is fixed in advance or independent of the latent records and network edges, with $|S_1|/n\to\lambda\in(0,1)$.
The strength parameter $\tau>0$ is fixed, and the noises $e_{ij}\sim\mathrm{Laplace}(0,\tau)$ are independent across nodes and coordinates and independent of the data, split, and fitting randomness.
The distribution $F$ has a Lipschitz density on a compact rectangle
$\mathcal S=\prod_{j=1}^p[a_j,b_j]$, where $a_j<b_j$, and this density is bounded above and bounded away from zero on $\mathcal S$.
\end{assumption}

With a rectangular support, the conditional supports do not depend on the preceding coordinates.
Integrating the joint density over the remaining coordinate intervals, we get marginal densities that are Lipschitz and bounded above and away from zero on their rectangles.
Taking their ratios, the conditional densities have the same properties, and therefore $F_j(t\mid u)$ is Lipschitz in $(t,u)$.
For $y=Q_j(v\mid u)$ and $y'=Q_j(v'\mid u')$, by the lower bound on the conditional density, we have
\[
c|y-y'|\le |F_j(y\mid u)-F_j(y'\mid u)|
\le |v-v'|+C\|u-u'\|,
\]
so each conditional quantile is also jointly Lipschitz.
We extend the true quantiles to $[0,1]$ by $Q_j(0\mid u)=a_j$ and $Q_j(1\mid u)=b_j$. The Lipschitz bound also holds at these endpoints.
With this regularity, we can control the sequential transformation uniformly.
Note that the model here has a fixed positive limiting edge density. A regime with vanishing density would need additional estimation conditions.

\begin{assumption}[Full-network estimation]\label{ass:realm-embedding}
There is a deterministic sequence $\delta_n\downarrow0$ such that the records returned by the joint fitting step satisfy
\begin{equation}\label{eq:realm-embedding}
\Pr\!\left\{\max_{i\in[n]}\|\hat x_i-x_i\|_\infty\le\delta_n\right\}\longrightarrow1.
\end{equation}
\end{assumption}

Assumption~\ref{ass:realm-embedding} is the uniform estimation requirement used in \citet[Assumption A4]{liu2025grand}.
We now give sufficient identification conditions under which it can be justified by likelihood estimation.
For this purpose, suppose that, in the same coordinates as $\mathcal S$, $\mathbb Ez_i=0$ and $\Sigma_z=\mathbb E(z_i z_i^\top)$ is diagonal with distinct positive entries.
We fix their ordering and use a common sign convention for the true and fitted coordinates that is stable at the population distribution.
These additional conditions are only used to justify Assumption~\ref{ass:realm-embedding}. The results conditional on that assumption do not need them.

Let $\bar z=n^{-1}\sum_i z_i$ and $S_n=n^{-1}\sum_i(z_i-\bar z)(z_i-\bar z)^\top$.
Let $O_n$ contain the ordered eigenvectors of $S_n$, with signs chosen toward the corresponding population axes, and define
\begin{align*}
z_i^\star&=O_n^\top(z_i-\bar z),\\
\alpha_i^\star&=\alpha_i+\bar z^\top z_i-\tfrac12\|\bar z\|^2,
\qquad x_i^\star=(\alpha_i^\star,z_i^\star).
\end{align*}
As in \citet[Equation (2)]{li2023statistical}, this change of coordinates does not change any edge logit:
\[
\alpha_i^\star+\alpha_j^\star+(z_i^\star)^\top z_j^\star
=\alpha_i+\alpha_j+z_i^\top z_j.
\]
The transformed positions are exactly centered and have a diagonal sample second moment.
By the compact support, we have $\|\bar z\|=O_P(n^{-1/2})$ and $\|S_n-\Sigma_z\|_{\mathrm{op}}=O_P(n^{-1/2})$.
By the fixed eigengap, the off-axis components of each eigenvector are bounded by a constant times $\|S_n-\Sigma_z\|_{\mathrm{op}}$. With the chosen ordering and signs, this gives $\|O_n-I_d\|_{\mathrm{op}}=O_P(n^{-1/2})$.
Since $\max_i\|z_i\|$ is bounded, both coordinate adjustments are uniformly small:
\[
\max_{i\in[n]}\|x_i^\star-x_i\|_\infty=O_P(n^{-1/2}).
\]

Conditional on the latent records, under Assumptions I--VI of \citet{li2023statistical} in this identified parameterization, \citet[Theorem 2.1]{li2023statistical} gives the uniform consistency of the constrained likelihood estimator relative to $x_i^\star$.
We use the same identifying convention for that estimator.
Combining the estimation error and the coordinate error, we have
\begin{align*}
\max_{i\in[n]}\|\hat x_i-x_i\|_\infty
&\le \max_{i\in[n]}\|\hat x_i-x_i^\star\|_\infty\\
&\quad+\max_{i\in[n]}\|x_i^\star-x_i\|_\infty
=o_P(1),
\end{align*}
which gives \eqref{eq:realm-embedding} for a suitable deterministic sequence $\delta_n\downarrow0$.
We keep Assumption~\ref{ass:realm-embedding} as the requirement on the computed joint fit.
The records $x_i^\star$ are only used in this identification argument.
All distributional arguments below use the original independent records $x_i\sim F$, and we do not need any independence among the fitted records.

To make the conditional-distribution estimation in Algorithm~\ref{alg:psr} explicit, we analyze the following kernel implementation.
For $k\in\{1,2\}$, let $m_k=|S_k|$ and let $\hat F_{k,1}$ be the empirical CDF of $\{\hat x_{i1}:i\in S_k\}$.
For $j\ge2$, set
\begin{equation}\label{eq:realm-kernel}
\hat F_{k,j}(t\mid u)=
\frac{\sum_{i\in S_k}\mathbf1\{\hat x_{ij}\le t\}
 K_j((u-\hat x_{i,1:j-1})/h_n)}
 {\sum_{i\in S_k}K_j((u-\hat x_{i,1:j-1})/h_n)}.
\end{equation}
When a denominator is zero, we use the marginal empirical CDF of coordinate $j$ on $S_k$ instead. The proof shows that this convention is not used on an event with probability tending to one.
Let $\hat Q_{k,j}$ denote the generalized inverse of $\hat F_{k,j}$.

\begin{assumption}[Conditional-distribution smoothing]\label{ass:realm-smoothing}
Each $K_j$ is a nonnegative probability kernel on $\mathbb R^{j-1}$, bounded, Lipschitz, compactly supported, and bounded away from zero on a neighborhood of the origin.
The deterministic bandwidth satisfies
\begin{equation}\label{eq:realm-bandwidth}
h_n\longrightarrow0,\qquad
\frac{\log n}{n h_n^{p-1}}\longrightarrow0,\qquad
\frac{\delta_n}{h_n}\longrightarrow0.
\end{equation}
\end{assumption}

These conditions require enough reference nodes in each kernel neighborhood and an embedding error smaller than the smoothing scale.
They do not require any convergence rate: for any $\delta_n\downarrow0$, a bandwidth that decreases slowly enough satisfies \eqref{eq:realm-bandwidth}.

\subsection{Uniform Consistency of the Conditional Distributions}

For the proof, let $\mathcal U_{j,n}=\prod_{\ell<j}[a_\ell-\delta_n,b_\ell+\delta_n]$ and let $\pi_j$ project a conditioning vector onto $\prod_{\ell<j}[a_\ell,b_\ell]$.
Outside this rectangle, we extend the true conditional distributions by evaluating them at $\pi_j u$.
For $j=1$, the conditioning domain is a singleton and the projection is omitted.
Throughout the proofs, $c,C$ denote positive constants depending only on the fixed support, density, kernels, dimension, split proportion, and strength parameter. Their values may change from display to display.

\begin{lemma}\label{lem:realm-cdf}
Under Assumptions~\ref{ass:realm-model}--\ref{ass:realm-smoothing},
\begin{equation}\label{eq:realm-cdf-consistency}
\Delta_n:=\max_{k,j}\sup_{u\in\mathcal U_{j,n},\,t\in\mathbb R}
|\hat F_{k,j}(t\mid u)-F_j(t\mid\pi_j u)|
\xrightarrow{P}0.
\end{equation}
Moreover,
\begin{equation}\label{eq:realm-quantile-consistency}
\max_{k,j}\sup_{u\in\mathcal U_{j,n},\,0<v<1}
|\hat Q_{k,j}(v\mid u)-Q_j(v\mid\pi_j u)|
\xrightarrow{P}0.
\end{equation}
All denominators in \eqref{eq:realm-kernel} are positive uniformly on these domains with probability tending to one.
\end{lemma}

\begin{proof}
We follow the oracle--perturbation decomposition in \citet[Lemmas B.1--B.2]{liu2025grand}.
Because the conditioning domains are enlarged and the bandwidths follow Assumption~\ref{ass:realm-smoothing}, we write out the conditional comparison explicitly.
Let
\[
\mathcal E_n=\left\{\max_{i\in[n]}\|\hat x_i-x_i\|_\infty\le\delta_n\right\}.
\]
By Assumption~\ref{ass:realm-embedding}, $\Pr(\mathcal E_n)\to1$.
Choose $c_0\in(0,\min\{\lambda,1-\lambda\})$.
Then both reference sizes satisfy $m_k\ge c_0n$ with probability tending to one.
Conditional only on the exogenous split, the true records in each group are i.i.d. from $F$.
Notice that the fitted records can depend on every edge of the original network.

For $j=1$, the marginal perturbation argument of \citet[Lemma B.1 and Corollary B.1]{liu2025grand}, together with the bounded marginal density, gives uniform consistency on $\mathcal E_n$.
For $j\ge2$, we fix a reference group, suppress its index, and write $m=m_k$, $q=j-1$, $X_i=x_{i,1:j-1}$, and $Y_i=x_{ij}$.
Let $K=K_j$, $h=h_n$, and define the normalized oracle sums
\[
\begin{aligned}
D_m(u)&=m^{-1}\sum_{i\in S_k}K((u-X_i)/h),\\
N_m(t,u)&=m^{-1}\sum_{i\in S_k}\mathbf1\{Y_i\le t\}K((u-X_i)/h).
\end{aligned}
\]
Write $D_h=\mathbb E D_m$ and $N_h=\mathbb E N_m$.
The marginal density of $X_i$ is bounded above and away from zero on its rectangle.
Since $K$ is positive near zero and $\delta_n=o(h)$, a fixed fraction of a small kernel neighborhood stays inside that rectangle, even when $u\in\mathcal U_{j,n}$ is outside it.
Therefore, we have
\[
c h^q\le D_h(u)\le C h^q,
\qquad u\in\mathcal U_{j,n}.
\]
Whenever a kernel weight is nonzero, $\|X_i-\pi_j u\|\le C h$.
Therefore, by the Lipschitz bound on the conditional CDF, we have
\[
\sup_{t,u}|N_h(t,u)/D_h(u)-F_j(t\mid\pi_j u)|\le C h.
\]

Next, we control the oracle sums uniformly.
Cover $\mathcal U_{j,n}$ by a grid of mesh $h/m$, and cover $[a_j,b_j]$ by a grid of mesh $1/m$.
For $p\ge2$, the bandwidth condition implies that $h^{p-1}\ge1/n$ eventually, and then $\log(1/h)=O(\log n)$.
So the number of grid points is polynomial in $n$.
At each grid point, the summands are bounded and their variances are at most $C h^q$.
By Bernstein's inequality \citep[Theorem 2.10]{boucheron2013concentration} and the union bound, the errors on the grid are
$O_P\{\sqrt{h^q\log n/m}+\log n/m\}$.
By the Lipschitz property of $K$, this bound extends to the points between conditioning grid points with an additional error of $O(1/m)$.
By monotonicity in $t$, each numerator is between its values at the two adjacent response grid points, whose expectations differ by at most $C h^q/m$.
Thus the same bound holds uniformly over $t\in\mathbb R$ and $u\in\mathcal U_{j,n}$.
After dividing by $h^q$, the bound is vanishing by Assumption~\ref{ass:realm-smoothing}.
In particular, with probability tending to one, $\inf_u D_m(u)\ge c h^q$, and the oracle conditional CDF $F_m^\circ=N_m/D_m$ satisfies
\[
\sup_{t,u}|F_m^\circ(t\mid u)-F_j(t\mid\pi_j u)|=o_P(1).
\]

It remains to transfer these bounds to the fitted records.
Let $R$ be a bound on the support radius of $K$.
On $\mathcal E_n$, for all sufficiently large $n$, a kernel weight can change only if $\|X_i-u\|\le(R+1)h$.
By the same grid and Bernstein argument, applied to the indicators of slightly enlarged balls, we have
\[
\sup_u m^{-1}\sum_{i\in S_k}
\mathbf1\{\|X_i-u\|\le(R+1)h\}=O_P(h^q).
\]
Each weight changes by at most $C\delta_n/h$.
Write $w_i(u)=K((u-X_i)/h)$ and $\hat w_i(u)=K((u-\hat X_i)/h)$, where $\hat X_i=\hat x_{i,1:j-1}$.
Then the total normalized absolute change satisfies
\[
\begin{aligned}
B_n&:=\sup_u m^{-1}\sum_{i\in S_k}|\hat w_i(u)-w_i(u)|\\
&=O_P(h^q\delta_n/h)=o_P(h^q)
\end{aligned}
\]
on $\mathcal E_n$.
Let $\hat D_m,\hat N_m$ denote the fitted sums. The perturbations of the responses give the deterministic bounds
\[
\begin{aligned}
|\hat D_m(u)-D_m(u)|&\le B_n,\\
N_m(t-\delta_n,u)-B_n
&\le\hat N_m(t,u)\\
&\le N_m(t+\delta_n,u)+B_n.
\end{aligned}
\]
Then the fitted denominator is at least $c h^q$ uniformly with probability tending to one.
Dividing the last bounds by this denominator, using $0\le N_m\le D_m$, and applying the Lipschitz bound in $t$, we have
\[
\begin{aligned}
&\sup_{t,u}|\hat F_{k,j}(t\mid u)-F_j(t\mid\pi_j u)|\\
&\quad\le\sup_{t,u}|F_m^\circ(t\mid u)-F_j(t\mid\pi_j u)|\\
&\qquad+C\delta_n+C B_n/h^q=o_P(1).
\end{aligned}
\]
Note that all concentration arguments are about the true i.i.d. records, while the perturbation comparisons are deterministic on $\mathcal E_n$.
When we apply the concentration inequalities, we do not condition on the fitted records or on $\mathcal E_n$.
Combining the finitely many groups and coordinates with $\Pr(\mathcal E_n^c)=o(1)$ proves \eqref{eq:realm-cdf-consistency} and the positivity of the denominators.

Finally, we extend the quantile comparison to all $0<v<1$.
On $\mathcal E_n$, every fitted quantile belongs to $[a_j-\delta_n,b_j+\delta_n]$.
For $\Delta_n<v<1-\Delta_n$, by the inverse-CDF sandwich used in the proofs of \citet[Theorems B.1--B.2]{liu2025grand}, we have
\[
\begin{aligned}
Q_j(v-\Delta_n\mid\pi_j u)
&\le\hat Q_{k,j}(v\mid u)\\
&\le Q_j(v+\Delta_n\mid\pi_j u).
\end{aligned}
\]
Since the conditional density is bounded away from zero, each true quantile is uniformly Lipschitz in $v$.
For $0<v\le\Delta_n<1/4$, we keep the upper bound and use $\hat Q_{k,j}(v\mid u)\ge a_j-\delta_n$ as the lower bound.
Since $Q_j(v\mid\pi_j u)-a_j\le C\Delta_n$, the error is at most $\delta_n+C\Delta_n$.
The case $1-\Delta_n\le v<1$ is very similar, using the lower quantile bound and the upper endpoint $b_j+\delta_n$.
Combining the interior and endpoint bounds, we have
\[
\sup_{k,j,u,\,0<v<1}
|\hat Q_{k,j}(v\mid u)-Q_j(v\mid\pi_j u)|
\le\delta_n+C\Delta_n
\]
on $\mathcal E_n\cap\{\Delta_n<1/4\}$, where $u\in\mathcal U_{j,n}$.
This proves \eqref{eq:realm-quantile-consistency}.
\end{proof}

\subsection{Proof of Theorem~\ref{thm:realm-latent}}

\begin{proof}
We first couple the PCR outputs to i.i.d. oracle records, then show that density correction only adds a vanishing shift, and finally transfer the distributional limits of the oracle records to the final records.
Write $\bar x_i=(\bar\alpha_i,\bar z_i)$ for the PCR output before density correction, and keep $\tilde x_i$ for the final record.

We start with the coupling of the PCR outputs. Using the notation of Lemma~\ref{lem:realm-cdf}, define
\begin{align*}
U_{ij}&=F_j(x_{ij}\mid x_{i,1:j-1}),\\
V_{ij}&=G_{\tau}(U_{ij}+e_{ij}),\\
T_{ij}&=Q_j(V_{ij}\mid T_{i,1:j-1}),
\end{align*}
recursively in $j$, with empty histories for $j=1$.
By the probability integral transform, applied successively to the continuous conditional distributions, $U_{i1},\ldots,U_{ip}$ are independent uniform variables.
Their independent Laplace perturbations have CDF $G_{\tau}$, so the $V_{ij}$ are again independent uniform variables.
Applying the conditional quantiles recursively, we get $T_i\sim F$.
Since the construction acts on each node and its own independent noises separately, $T_1,\ldots,T_n\overset{\mathrm{iid}}{\sim}F$.
Notice that in REALM this is an unconditional oracle law, as the construction only uses the i.i.d. true records and their independent noises.
It does not need independence between an oracle record and a fitted reference group.

Let $k(i)$ be the reference group for node $i$, so $k(i)=3-k$ when $i\in S_k$, and define the implemented output on the probability scale as
\[
\hat V_{ij}=G_{\tau}\!\left\{
\hat F_{k(i),j}(\hat x_{ij}\mid\hat x_{i,1:j-1})+e_{ij}
\right\}.
\]
The PCR output before density correction satisfies
$\bar x_{ij}=\hat Q_{k(i),j}(\hat V_{ij}\mid\bar x_{i,1:j-1})$.
On $\mathcal E_n$, every fitted coordinate lies in its $\delta_n$-enlarged support interval.
Each estimated quantile returns a fitted coordinate value, and then by induction over $j$, both the fitted and the perturbed conditioning histories lie in $\mathcal U_{j,n}$.
Therefore, the uniform bounds of Lemma~\ref{lem:realm-cdf} apply at all arguments used by the algorithm, including its random perturbed histories.

The density of a uniform variable plus independent Laplace noise is the integral of the Laplace density over an interval of length one, so it is at most one.
Thus $G_{\tau}$ is $1$-Lipschitz.
Since the two transformations use the same $e_{ij}$, on $\mathcal E_n$ we have
\[
\max_i|\hat V_{ij}-V_{ij}|\le\Delta_n+C\delta_n.
\]
To compare the inverse transformations, we insert the intermediate value
$Q_j(\hat V_{ij}\mid\pi_j\bar x_{i,1:j-1})$.
By the uniform quantile bound in the previous proof, the error between the fitted and true inverses is at most $\delta_n+C\Delta_n$.
Then by the Lipschitz property of the true quantiles, we have
\[
\begin{aligned}
|\bar x_{ij}-T_{ij}|
&\le\delta_n+C\Delta_n+C|\hat V_{ij}-V_{ij}|\\
&\quad+C\|\pi_j\bar x_{i,1:j-1}-T_{i,1:j-1}\|_\infty.
\end{aligned}
\]
Projecting onto the true rectangle cannot increase the distance from $T_{i,1:j-1}$.
Thus, with $R_{0,n}=0$ and
$R_{j,n}=\max_i\max_{\ell\le j}|\bar x_{i\ell}-T_{i\ell}|$,
\[
R_{j,n}\le C(\delta_n+\Delta_n)+(1+C)R_{j-1,n}.
\]
As $p$ is fixed, iterating this bound gives $R_{p,n}\le C_p(\delta_n+\Delta_n)$ on an event with probability tending to one.
This single event controls both directions of PCR and every node at the same time, and shows that
\begin{equation}\label{eq:realm-oracle-coupling}
r_n:=\max_{i\in[n]}\|\bar x_i-T_i\|_\infty
\xrightarrow{P}0.
\end{equation}

Next, we control the density correction. We start by showing that the observed and fitted edge densities have the same limit, using only the coupling in \eqref{eq:realm-oracle-coupling}.
For records $y=(y_1,\ldots,y_n)$, define
\begin{align*}
D_n(y)&=\frac{2}{n(n-1)}\sum_{i<j}W(y_i,y_j),\\
\mu&=\mathbb E W(x_1,x_2)\in(0,1).
\end{align*}
For either of the i.i.d. sequences $x_1,\ldots,x_n$ and $T_1,\ldots,T_n$, the expectation of $D_n$ is $\mu$, and changing one record changes $D_n$ by at most $2/n$.
The sum of the squared bounded-difference constants is at most $4/n$, so by \citet[Lemma F.2]{liu2025grand} we have
\[
D_n(x)\xrightarrow{P}\mu,\qquad D_n(T)\xrightarrow{P}\mu.
\]
Let $a_n=\bar d(A)$ be the observed edge density, as defined in Section~\ref{sec:method}.
Conditional on the true records, its mean is $D_n(x)$, and by the independence of the Bernoulli edges, its variance is at most $1/\{2n(n-1)\}$.
Therefore, by Chebyshev's inequality, $a_n-D_n(x)=o_P(1)$.

With $\bar\theta_{ij}=\bar\alpha_i+\bar\alpha_j+\bar z_i^\top\bar z_j$, define
\[
q_n(c)=\frac{2}{n(n-1)}\sum_{i<j}\sigma(\bar\theta_{ij}+2c).
\]
This is the expected edge density after adding $c$ to every degree parameter, and $q_n(0)=D_n(\bar x)$.
On $\mathcal E_n$, the records $\bar x_i$ lie in a fixed compact enlargement of $\mathcal S$.
The logistic function $W$ is Lipschitz there, and then by \eqref{eq:realm-oracle-coupling} we have
\[
|q_n(0)-D_n(T)|\le C r_n=o_P(1).
\]
Therefore, $a_n,q_n(0)\xrightarrow{P}\mu$, and $0<a_n<1$ with probability tending to one.
Let $c_n$ denote the cumulative shift when density correction terminates.

On $\mathcal E_n$, the scores before density correction are uniformly bounded by a fixed constant, because the estimated quantiles stay in a fixed bounded enlargement of $\mathcal S$.
As $\sigma'(t)>0$ for finite $t$, there is a fixed $b_0>0$ such that
\[
\inf_{|c|\le1}q_n'(c)\ge b_0.
\]
For $0<a_n<1$, the continuous function $q_n$ increases strictly from zero to one, so there is a unique finite $c_n^*$ with $q_n(c_n^*)=a_n$.
On the additional event $|a_n-q_n(0)|<b_0$, the derivative bound puts this root in $(-1,1)$ and gives
\[
|c_n^*|\le b_0^{-1}|a_n-q_n(0)|\xrightarrow{P}0.
\]
All of these events have probability tending to one.
The exceptional-output convention in the theorem covers the inputs on which density correction is not defined.

We now look at the actual update. In terms of cumulative shifts, it is
\[
\begin{aligned}
c^{(s+1)}&=\Phi_n(c^{(s)}),\qquad c^{(0)}=0,\\
\Phi_n(c)&=c+\tfrac12\log\{a_n/q_n(c)\}.
\end{aligned}
\]
Writing $p_{ij}(c)=\sigma(\bar\theta_{ij}+2c)$, we have
\[
\frac{q_n'(c)}{q_n(c)}
=2\frac{\sum_{i<j}p_{ij}(c)\{1-p_{ij}(c)\}}
        {\sum_{i<j}p_{ij}(c)}\in(0,2).
\]
Therefore, $0<\Phi_n'(c)<1$, and $\Phi_n(c_n^*)=c_n^*$.
If $c<c_n^*$, the logarithmic increment is positive, and by the monotonicity of $\Phi_n$, $c<\Phi_n(c)<c_n^*$.
If $c>c_n^*$, the inequalities are reversed: $c_n^*<\Phi_n(c)<c$.
Therefore, the iterates converge monotonically to a limit between zero and $c_n^*$.
By the continuity of $\Phi_n$, this limit is a fixed point, and thus it must be $c_n^*$.
For each fixed $n$, the density discrepancy $|q_n(c^{(s)})-a_n|$ is therefore vanishing as $s\to\infty$.
Then the loop reaches any positive stopping tolerance in finitely many iterations, and the shift at the stopping time satisfies $|c_n|\le|c_n^*|=o_P(1)$.

The final records are $\tilde x_i=(\bar\alpha_i+c_n,\bar z_i)$.
Combining the vanishing shift with \eqref{eq:realm-oracle-coupling}, we get
\begin{equation}\label{eq:realm-corrected-coupling}
s_n:=\max_{i\in[n]}\|\tilde x_i-T_i\|_\infty
\le r_n+|c_n|\xrightarrow{P}0.
\end{equation}
These conclusions hold on events with probability tending to one, so the arbitrary outputs on the exceptional inputs do not affect the convergence.

Finally, we prove the distributional consistency of the final records. Let $F_n^T$ be the empirical CDF of the oracle records.
To see that $\sup_t|F_n^T(t)-F(t)|\xrightarrow{P}0$, fix a finite rectangular grid of mesh $\eta$ on $\mathcal S$.
At its finitely many vertices, the empirical CDF converges in probability by the law of large numbers.
By monotonicity, every other value is between the values at adjacent grid vertices, and by the bounded marginal densities, the corresponding difference of the population CDF is at most $C\eta$.
Letting $n\to\infty$ and then $\eta\downarrow0$ proves the uniform convergence.
For each realization, the coupling implies that
\[
F_n^T(t-s_n\mathbf1)\le\tilde F_n(t)
\le F_n^T(t+s_n\mathbf1),\qquad t\in\mathbb R^p.
\]
Since the marginal densities are bounded, the probability of the coordinate strips between either orthant and its shift by $\eta\mathbf1$ is at most $C\eta$ uniformly.
Therefore, we have
\[
\sup_t|\tilde F_n(t)-F(t)|
\le\sup_t|F_n^T(t)-F(t)|+C s_n\xrightarrow{P}0,
\]
which proves \eqref{eq:realm-empirical} without any independence assumption on the released records.
For their individual laws, fix $\eta>0$ and use the same orthant inclusions on $\{s_n\le\eta\}$.
As every $T_i$ has distribution $F$,
\[
\max_i\sup_t|\Pr(\tilde x_i\le t)-F(t)|
\le\Pr(s_n>\eta)+C\eta.
\]
Letting $n\to\infty$ and then $\eta\downarrow0$ proves \eqref{eq:realm-marginal} under the full probability law stated in the theorem.
\end{proof}

\subsection{Proof of Theorem~\ref{thm:realm-moments}}

\begin{proof}
We use the coupling of the final records in \eqref{eq:realm-corrected-coupling} to control the conditional expected motif counts, and then control the fluctuation from drawing the released edges.
When $r=1$, both motif densities equal one, so we assume $r\ge2$ and write $e_R=|E(R)|\ge1$.
For records $y=(y_1,\ldots,y_n)$, define
\[
\begin{aligned}
h_R(y_1,\ldots,y_r)&=\prod_{\{a,b\}\in E(R)}W(y_a,y_b),\\
M_R(y)&=\frac{1}{(n)_r}\sum_{i_1,\ldots,i_r\ \mathrm{distinct}}
h_R(y_{i_1},\ldots,y_{i_r}),
\end{aligned}
\]
and let $\theta_R=\mathbb E h_R(x_1,\ldots,x_r)$.
For a network generated from the records $y$, $M_R(y)$ is its conditional expected motif density.
This identity holds for any fixed records, so it also holds for dependent random records after conditioning on them.

We first consider either of the i.i.d. sequences $x_1,\ldots,x_n$ and $T_1,\ldots,T_n$ from the previous proof.
The expectation of $M_R$ is exactly $\theta_R$, because every ordered tuple in the sum has distinct indices.
Changing one record affects at most $r(n-1)_{r-1}$ summands, each in $[0,1]$, and thus changes $M_R$ by at most $r/n$.
The sum of the squared bounded-difference constants is at most $r^2/n$, and then McDiarmid's inequality, in the form of \citet[Lemma F.2]{liu2025grand}, gives
\[
M_R(x)\xrightarrow{P}\theta_R,
\qquad M_R(T)\xrightarrow{P}\theta_R.
\]
Note that these two applications do not need the sequences $x$ and $T$ to be independent of each other.

Next, we compare the final records with the oracle records.
By \eqref{eq:realm-corrected-coupling}, the event $\{s_n\le1\}$ has probability tending to one.
On this event, all final records lie in a fixed compact enlargement of $\mathcal S$.
The logistic generative function is Lipschitz on this enlargement, that is, for a fixed $L_W<\infty$,
\[
|W(y,y')-W(t,t')|
\le L_W\max\{\|y-t\|_\infty,\|y'-t'\|_\infty\}.
\]
Therefore, by the telescoping product inequality in \citet[Lemma F.1]{liu2025grand}, for our labeled-motif normalization, we have
\[
|M_R(\tilde x)-M_R(T)|\le e_R L_W s_n=o_P(1).
\]
This comparison is deterministic on the coupling event, so it holds even though the final records are dependent.
Therefore, $M_R(\tilde x)\xrightarrow{P}\theta_R$ as well.

Finally, let $\mathcal H_n$ be the sigma-field generated by the true records, the original network, the fitting randomness, the split, and the PCR noises.
Since density correction is determined by the original network and the PCR outputs, the final records are $\mathcal H_n$-measurable.
On the event that density correction is well defined and terminates, conditional on $\mathcal H_n$, the entries of $\tilde A$ above the diagonal are independent and its expected motif density is $M_R(\tilde x)$.
This event is $\mathcal H_n$-measurable, and by Theorem~\ref{thm:realm-latent} it has probability tending to one.
Changing one edge affects at most $2e_R(n-2)_{r-2}$ summands of \eqref{eq:realm-motif}, and thus changes the normalized count by at most $2e_R/\{n(n-1)\}$.
The sum of the squared bounded-difference constants over all $n(n-1)/2$ edges is at most $2e_R^2/\{n(n-1)\}$.
Applying \citet[Lemma F.2]{liu2025grand} conditionally, on this event and for each $\eta>0$, we have
\[
\begin{aligned}
&\Pr\!\left\{|t_R(\tilde A)-M_R(\tilde x)|>\eta
\mid\mathcal H_n\right\}\\
&\hspace{2em}\le 2\exp\{-\eta^2n(n-1)/e_R^2\}\longrightarrow0.
\end{aligned}
\]
The bound is uniform over this event.
Taking expectations and adding the probability of its complement, we get an unconditional bound that is also vanishing.
The same edge argument applies to $A$ conditional on the true records, under which its edges are independent.
Therefore, $t_R(A)-M_R(x)=o_P(1)$ and $t_R(\tilde A)-M_R(\tilde x)=o_P(1)$.
Combining these two fluctuation bounds with the convergence of both conditional expectations to $\theta_R$ proves \eqref{eq:realm-motif-consistency}.
\end{proof}

\vfill

\end{document}